%% file: main.tex
\documentclass[10pt,twocolumn,letterpaper]{article}

\usepackage[pagenumbers]{wacv}

\definecolor{wacvblue}{rgb}{0.21,0.49,0.74}
\usepackage[pagebackref,breaklinks,colorlinks,allcolors=wacvblue]{hyperref}

\usepackage{xspace}
\usepackage{subcaption}
\usepackage{mathtools}
\usepackage{amsmath}
\usepackage{enumitem}
\usepackage{multirow}
\usepackage{wrapfig}
\usepackage{float}
\usepackage{dblfloatfix}
\usepackage{placeins}

\def\wacvPaperID{3070}
\def\confName{WACV}
\def\confYear{2027}

\newcommand{\proposed}{\textsf{PerVRA}\xspace}

\title{Personalized Visual Representation Alignment for Generative Multimodal Recommendation}

\author{
Seonwoo Choi$^{1}$ \qquad Kibum Kim$^{2}$ \qquad Chanyoung Park$^{2}$ \qquad Donghyun Kim$^{1\dagger}$\\
{\normalsize $^{1}$Korea University, South Korea \quad $^{2}$Korea Advanced Institute of Science and Technology, South Korea}\\
{\tt\small \{doldol9080, d\_kim\}@korea.ac.kr \quad \{kb.kim, cy.park\}@kaist.ac.kr} \quad {\small $^{\dagger}$Corresponding author}
}

\begin{document}
\crefname{appendix}{Sup.}{Sup.}
\maketitle
\thispagestyle{empty}
\AddToShipoutPicture*{\AtPageLowerLeft{\put(\LenToUnit{0.5\paperwidth},\LenToUnit{0.3in}){\makebox[0pt][c]{\parbox[b]{\textwidth}{\centering\scriptsize
Accepted to the IEEE/CVF Winter Conference on Applications of Computer Vision (WACV) 2027.\\
\copyright~2027 IEEE. Personal use of this material is permitted. Permission from IEEE must be obtained for all other uses, in any current or future media, including reprinting/republishing this material for advertising or promotional purposes, creating new collective works, for resale or redistribution to servers or lists, or reuse of any copyrighted component of this work in other works.}}}}}
\input{sec/0_abstract}
\input{sec/1_intro}
\input{sec/2_related_work}
\input{sec/3_method}
\input{sec/4_experiments}
\input{sec/5_conclusion}

{
    \small
    \bibliographystyle{ieeenat_fullname}
    \bibliography{main}
}

\clearpage
\appendix
\crefalias{section}{appendix}
\maketitlesupplementary
\input{sec/supple}

\end{document}

%% file: sec/0_abstract.tex
\begin{abstract}
With the development of Vision-Language Models (VLMs) for multimodal understanding, recommender systems have increasingly leveraged them to process heterogeneous sources of user-interacted items for recommendation. By fine-tuning VLMs on user interaction data, prior works have adapted these models to capture user preferences, enabling personalized multimodal recommendation. Despite these advances, however, we identify two key limitations: 1) \textit{the visual features directly extracted by vision encoders (e.g., CLIP) are insufficient for capturing personalized user preferences}, as such encoders are generally trained for generic visual perception rather than capturing user-specific preferences; and 2) \textit{existing VLM-based methods often underutilize visual features of user-interacted items in later LLM layers}, relying instead on textual descriptions for recommendation—an unexpected bias that diminishes the contribution of visual features.
To address these two limitations, we propose~\proposed{}, a VLM-based recommendation model consisting of a Personalized Visual Representation Learning (PVRL) module and a Personalized Multimodal Alignment (PMA) module. Specifically, we employ dual contrastive learning, where each module is equipped with its own contrastive objective:
The PVRL module learns personalized visual features from user interaction history, while the PMA module enhances the contribution of visual features to the VLMs by explicitly aligning them with text features. Extensive experiments on real-world Amazon and H\&M Fashion datasets demonstrate that~\proposed{} consistently outperforms strong VLM-based methods over diverse personalized tasks. Moreover, our ablation studies show that addressing these two limitations is critical for building effective VLM-based recommender systems.
\end{abstract}

%% file: sec/1_intro.tex
\section{Introduction}
The rise of personalization has become a cornerstone in delivering user experiences that adapt to individual needs and preferences~\citep{meng2020heterogeneous,li2023personalized,geng2022recommendation,deldjoo2022leveraging}.  In digital environments, users interact with heterogeneous data sources—such as reviews, product descriptions, prices, and images. As users increasingly rely on information from multiple modalities, it becomes essential to design personalization systems that unify these heterogeneous inputs and translate them into more accurate and meaningful recommendations. Advances in Vision-Language Models~\citep{Alayrac2022Flamingo, Liu2023VIT, Achiam2023GPT4, Anthropic2024Claude3} (VLMs) have created new opportunities across industries, introducing a paradigm shift in recommender systems. By leveraging heterogeneous multimodal data (\eg, images and text descriptions) with VLMs, these systems can more effectively infer user preferences and support a variety of personalized recommendation tasks, including sequential recommendation, multimodal search, and personalized item selection~\citep{geng2023vip5,Wei2024UnifiedMM}.

\begin{figure*}[t]
    \centering
    \vspace{-0.15mm}
    \includegraphics[width=0.89\textwidth]{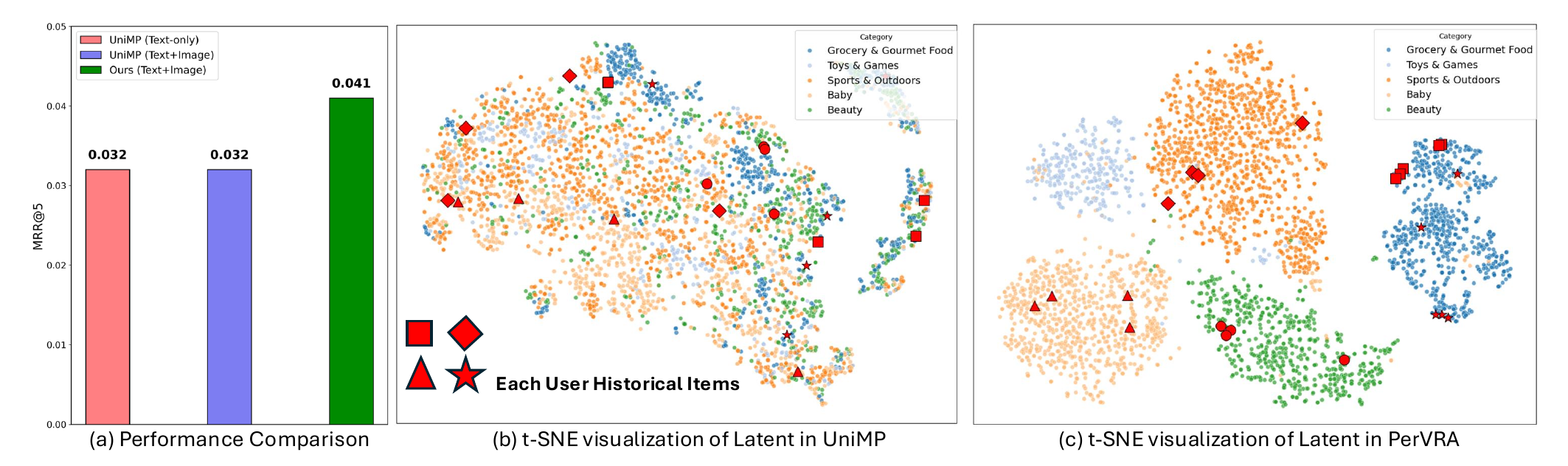}
    \vspace{-4mm}
    \caption{(a) Performance on Amazon Reviews. UniMP (Text-only) achieves comparable performance to its multimodal variant, while \proposed achieves the best results by fully leveraging visual information. (b, c) t-SNE visualization of item latents in VLMs. User historical items concentrate within relevant categories (e.g., beauty). \proposed yields distinct clusters by both category and user preference.}
    \vspace{-4mm}
    \label{fig:fig_1}
\end{figure*}

Specifically, several early works~\citep{geng2023vip5,Wei2024UnifiedMM} leverage pre-trained VLMs trained on large-scale web data for personalized recommendation.  We identify two key limitations of naively applying VLMs to recommendations. First, in these methods, frozen vision encoders are used to extract visual features from item images, which are then provided as inputs to Large Language Models (LLMs). Despite their strong discriminative capability for perception and classification, vision encoders fall short in modeling individual user preferences, such as favored styles, colors, categories, or shapes. For example, if a user prefers kitchen-related items, objects like knives and frying pans should be embedded closer together, rather than treated as distinct and unrelated classes. Second, we observe that VLMs tend to overemphasize textual tokens while underutilizing visual information from user history, which is crucial for accurately capturing user preferences. This is consistent with prior work~\citep{kaduri2025s,yoon2025visual}, which shows that rich and detailed visual cues are often diminished in VLMs. In Figure~\ref{fig:fig_1}-(a), we compare previous VLM recommenders evaluated on text-only and multimodal data. While the text-only and multimodal variants achieve comparable performance, our proposed model with personalized visual representation alignment achieves a significant performance gain.

To address these two limitations, we propose a Personalized Visual Representation Alignment (\proposed) framework for a VLM-based recommendation model to enhance multimodal recommendation. \proposed consists of two objectives:
(1) Personalized Visual Representation Learning (PVRL), which refines vision features by leveraging items from users’ historical interactions, enabling the model to capture user-specific preferences such as styles, colors, or categories; and
(2) Personalized Multimodal Alignment (PMA), which guides textual features in the LLM with the enhanced visual representations, jointly aligning vision and text in a personalized embedding space.
Through these objectives, \proposed effectively reshapes the multimodal space toward recommendation objectives, allowing personalized visual information to be fully utilized in the final prediction.

These objectives are achieved through our proposed dual personalized contrastive learning for recommendation, which is designed to jointly capture user-level preferences and recommendation-level distinctions.
(1) User-oriented contrastive learning encourages all items from a user’s historical interactions to be embedded close to each other in the latent space by treating them as positives. This design ensures that the learned visual representations reflect consistent user-specific preferences, such as favored styles, colors, or categories.
(2) Recommendation-oriented contrastive learning complements this by contrasting the target recommendation items against the historical items, thereby learning to emphasize the distinguishing factors that make certain items more relevant for recommendation. Together, these two complementary objectives enforce both coherence within a user’s historical interactions and discriminability for recommendation targets, resulting in a more personalized and effective multimodal alignment. In Figure~\ref{fig:fig_1}-(b), we compare latent item representations in VLMs between the baselines and our method. Each dot color represents a category, while red markers denote each user’s historical items. While the baseline exhibits entangled category representations with scattered user history items, our approach yields well-separated clusters by both categories and user histories.

We build~\proposed{} on top of the state-of-the-art multimodal recommendation model, UniMP~\citep{Wei2024UnifiedMM}, and evaluate its effectiveness across a variety of personalized recommendation tasks. \proposed{} is applied only during training and introduces no additional cost at inference time, while significantly enhancing recommendation performance. Overall, our contributions can be summarized as follows:
\begin{itemize}
    \item We analyze limitations of existing VLM-based recommender systems, showing that frozen vision encoders overlook user-specific preferences and that visual cues are often underutilized compared to textual tokens.
    \item We propose \proposed, a Personalized Visual Representation Alignment framework, which introduces personalized visual representation learning (PVRL) and personalized multimodal alignment (PMA) to refine vision features from user histories and align them with textual features in LLMs.
    \item We design a dual personalized contrastive learning scheme to jointly capture user-level coherence and recommendation-level discriminability, and demonstrate that integrating \proposed into UniMP yields consistent improvements across diverse recommendation tasks without additional inference cost, while generalizing to related tasks such as preference prediction, personalized image selection, and multimodal search.
\end{itemize}

%% file: sec/2_related_work.tex
\section{Related Work}
\label{gen_inst}

\noindent\textbf{Multimodal Recommendation.} Multimodal recommendation has widely explored the use of auxiliary item
information, such as images and text, to enhance collaborative and sequential
recommendation~\citep{wei2019mmgcn, tao2020mgat, zhang2021mining, liu2024multimodal}.
Early methods such as VBPR~\citep{He2016VBPR} incorporated visual features
into latent factor models, while subsequent approaches integrated visual and
textual information through multimodal meta-learning or sequence modeling
architectures~\citep{Pan2022MMMeta,Liang2023MMMLP}. More recent studies
further leverage multimodal pretraining and contrastive learning to capture
cross-modal and sequential correlations~\citep{Zhang2024Multimodal}.
Despite their effectiveness, since these studies rely on each individually trained modality, a gap arises between modalities, which in turn negatively impacts recommendation performance.

\begin{figure*}[t]
    \centering
        \includegraphics[width=0.82\linewidth]{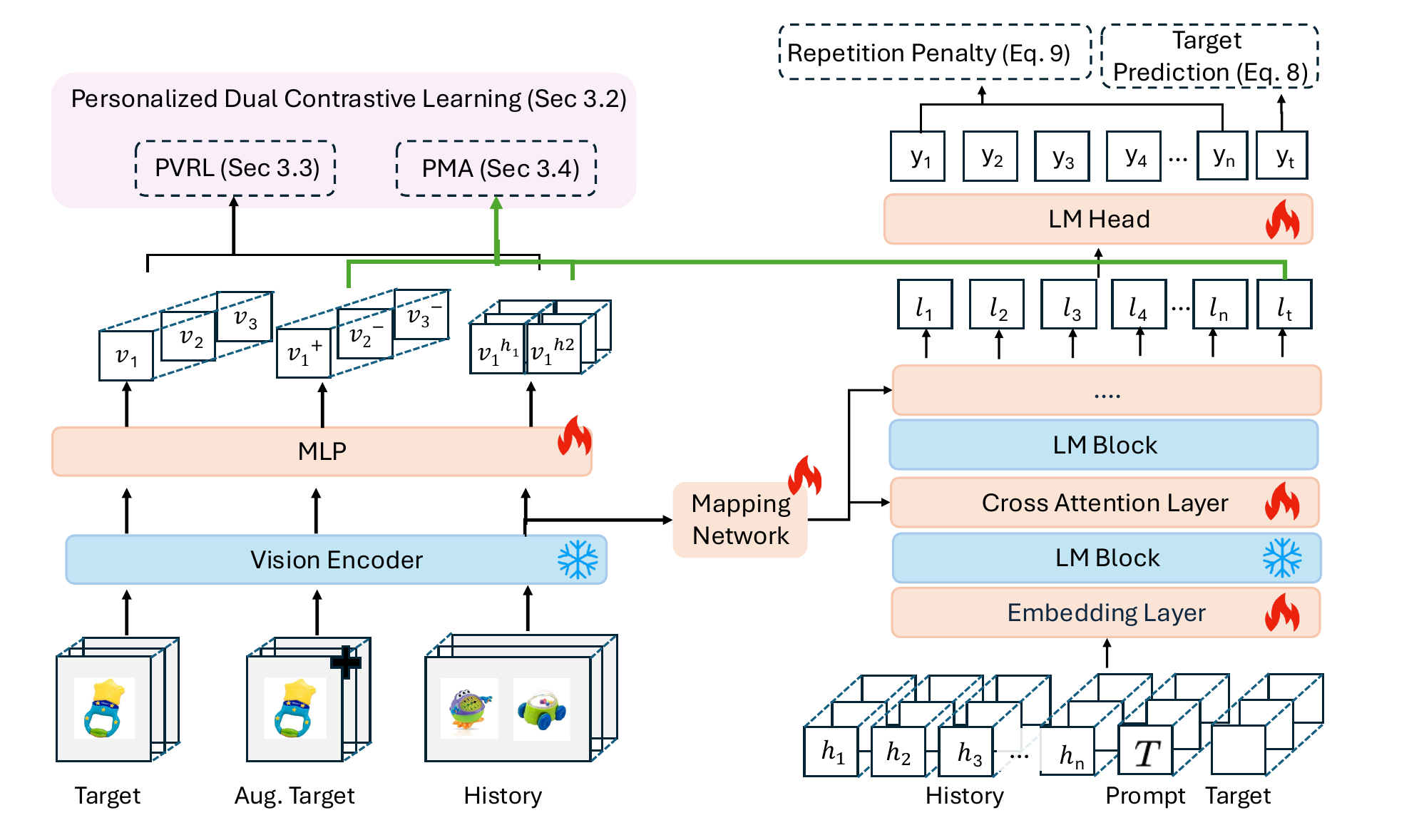}
        \label{fig:method}
    \vspace{-4mm}
    \caption{Overview of \proposed, which enhances personalized multimodal recommendation through two key components: Personalized Visual Representation Learning (PVRL), which refines visual features for personalization, and Personalized Multimodal Alignment (PMA), which guides textual representations in the LLM using personalized visual signals. A dual contrastive learning strategy jointly captures user-level coherence and recommendation-level discriminability by treating historical items in a dual role. The final objective combines these contrastive losses with task-specific recommendation and repetition penalty loss. }
    \vspace{-4mm}
    \label{fig_method}
\end{figure*}

\noindent\textbf{Personalized Recommendation using Vision-Language Models.}
With the success of Vision-Language Models (VLMs), their applications in personalized recommendation have gained increasing attention.
Rec-GPT4V~\citep{Liu2024RecGPT4V} proposed the Visual-Summary Thought (VST) mechanism, which integrates image summaries with textual titles, consistently improving the performance of multimodal sequential recommendation (MMSR).
\citet{Zhou2025LVLM_MSR} introduced MSR-Bench to explore how vision-language models can be applied to recommendation using different strategies.
I-LLMRec~\citep{Kim2025ImageRec} directly employed images as item representations to reduce token usage while preserving semantic information, enhancing robustness against textual noise.
Towards a foundation model for multi-task learning with vision-language models, VIP5~\citep{geng2023vip5} incorporates visual information with multiple instruction templates across different tasks.
Similarly, UniMP~\citep{Wei2024UnifiedMM} incorporated images, texts, and cross-modal histories into a unified framework to tackle diverse personalization tasks.
These studies highlight the potential of VLMs to enhance multimodal personalized recommendation. However, existing VLM-based recommender systems struggle to capture the personalized visual features since they simply rely on the general-purpose vision-language models that do not have user preference, making them ineffective at modeling users’ visual preferences.

\noindent\textbf{Contrastive Learning for Recommendation.}
Contrastive learning~\citep{chen2020simple,xie2022contrastive} has emerged as a powerful tool for learning representations and could also enhance generalization in recommendation systems and address data sparsity. Traditional approaches focus on user–item interactions, whereas recent methods leverage auxiliary information, such as reviews, to enrich latent representations.
For example, ReHCL \citep{Wang2024EHCL} constructs topic-based and semantic graphs from user and item reviews, strengthens node representations through cross-view contrastive learning by incorporating rating–review correlations.
Similarly, the ReCAFR \citep{Dong2025CFR} aligns user–item–review representations in a shared embedding space, enabling robust learning even when review data is limited.
These studies demonstrate that contrastive learning effectively utilizes multi-layer information (review, user, item), ensures alignment between users and items.
However, existing VLM-based recommenders struggle to model personalized visual features, as they rely on general-purpose models without user preferences. To address this, we propose dual contrastive learning that learns personalized visual representations and aligns them with textual information.

%% file: sec/3_method.tex
\section{Method}
\label{headings}

We propose a Personalized Visual Representation Alignment (\proposed) framework that leverages users’ historical interactions to learn personalized multimodal representations for recommendation illustrated in Figure~\ref{fig_method}. Sec.~\ref{method:pre} provides preliminaries on applying VLMs to personalized multimodal recommendation. \proposed employs dual contrastive learning objectives, which jointly capture user-level coherence and recommendation-level discriminability in Sec.~\ref{method:dual_contrastive}. These objectives are applied within the representation spaces of VLMs through two components: personalized visual representation learning in Sec.~\ref{method:PVRL} and personalized multimodal alignment in Sec.~\ref{method:PMA}. By integrating these components, \proposed reshapes the multimodal embedding space to more effectively capture individual user preferences in Sec.~\ref{method:overall}.

\subsection{Preliminary: Recommendation with Heterogeneous User History Information}
\label{method:pre}
\proposed is built on top of the state-of-the-art multimodal recommendation model UniMP~\citep{Wei2024UnifiedMM}, which we select for its strong baseline performance and effectiveness in diverse personalized multimodal recommendation tasks using heterogeneous user history data.

User interaction histories in personalized recommendation extend beyond simple item IDs and often include multimodal attributes such as product images, textual descriptions, categories, and prices. To leverage multimodal information, we represent each item with an attribute dictionary that encodes heterogeneous key–value pairs together with its visual feature. These attributes are expressed in natural language, making them directly compatible with language models. We then linearize the dictionary into a sequence, inserting special tokens like [IMG] to indicate visual inputs and [EOC] to signal the end of each item’s representation as follows:
\begin{equation}
    h_i = \left\{\operatorname{[IMG]}, k_1, v_1, k_2, v_2, \ldots, k_m, v_m, \operatorname{[EOC]}\right\},
\end{equation}
Here, $k$ refers to the attribute type (\eg, category), while $v$ specifies its associated value (\eg, Laptop) from an item $i$. To represent a user’s ($u_j$) interaction history, we concatenate all item sequences into a single unified sequence, referred to as the user sentence:
\begin{equation}
u_n = \{ \operatorname{[CLS]}, h_1, h_2, \ldots, h_n \},
\end{equation}

By concatenating these item sequences into a user sentence prefixed with [CLS], the model can process full multimodal histories instead of relying only on textual or ID-based inputs.

With $u_n$, we make an appropriate prompt with an instruction tuning for each recommendation task. For example, in sequential recommendation, we use the task instruction $T$, ``Given $u_n$, what is the next item recommended to the user? '' (see details in \cref{task}).

\subsection{Dual Contrastive Learning for Personalized Representation}
\label{method:dual_contrastive}
To optimize personalized representations in VLMs, we introduce a dual personalized contrastive learning tailored for recommendation. The goal is to simultaneously capture \textit{user-level preferences} (\ie, user-oriented contrastive learning) and \textit{recommendation-level discriminability} (\ie, recommendation-oriented contrastive learning) within the multimodal embedding space. Specifically, our approach consists of two complementary objectives:

\noindent\textbf{User-oriented Contrastive Learning (UCL).} This objective treats all items from a user’s historical interactions as positives, encouraging them to be embedded close to each other in the latent space. In doing so, the model learns consistent visual representations that reflect user-specific preferences such as styles, colors, categories, or shapes.

Formally, let $z$ denote the feature representation of an image or text from each model, $z^+$ an augmented version of $z$ (via dropout), $z^-$ the representation of a negative item sampled from in-batch examples, and $z^h$ the set of features corresponding to a user’s historical items. We compute cosine similarities as
$s_{pos}=\cos(z,z^+)$,
$s_{neg}=\cos(z,z^-)$, and
$s_{hist}=\cos(z,z^h)$.

To incorporate user history into the representation space, we treat $z^h$ as additional positives alongside $z^+$, encouraging the target item to be closer to both its augmentation and its $N$ historical items, with $B$ denoting the batch size:

\begin{equation}
\begin{gathered}
\mathcal{L}_{\mathrm{UCL}}
= -\log
\frac{
    \exp(s_{pos} / \tau)
    + \sum_{n=1}^{N} \exp(s_{hist,n} / \tau)
}{
    \mathcal{D}
}, \\
\mathcal{D}
= \exp(s_{pos} / \tau)
  \!+\!\!\sum_{n=1}^{N}\!\exp(s_{hist,n} / \tau)
  \!+\!\!\sum_{b=1}^{B-1}\!\exp(s_{neg,b} / \tau).
\end{gathered}
\end{equation}

\noindent\textbf{Recommendation-oriented Contrastive Learning (RCL).} Complementary to UCL, this objective emphasizes the discriminability of target items by contrasting them against the user’s historical items. \textit{Unlike UCL, here history items are treated as challenging negatives}, forcing the model to distinguish the target recommendation from items the user has already interacted with, while still aligning with the ground-truth positive:

\begin{equation}
\begin{gathered}
\mathcal{L}_{\mathrm{RCL}}
= -\log
\frac{
    \exp(s_{pos} / \tau)
}{
    \mathcal{D}
}, \\
\mathcal{D}
= \exp(s_{pos} / \tau)
  \!+\!\!\sum_{n=1}^{N}\!\exp(s_{hist,n} / \tau).
\end{gathered}
\end{equation}

The core idea of dual contrastive learning is to leverage a user’s historical items in a \textbf{dual role}. On one hand, they are treated as \textbf{positives}, enabling the model to capture user-specific preferences such as colors, categories, and shapes. On the other hand, they are treated as \textbf{negatives}, preventing the model from simply reproducing past choices and encouraging it to focus on recommendation-oriented distinctions between new candidate items and historical interactions.

Together, these dual contrastive learning objectives enable the model
to learn personalized visual features (Sec.~\ref{method:PVRL}) that
capture both consistency across a user's history and discriminability
for new recommendations. Unlike standard contrastive learning, which
mainly relies on augmented positives and sampled negatives, our dual
objective assigns complementary roles to the same user history: historical
items serve as positives in UCL to form a coherent user preference space,
while they serve as hard negatives in RCL to distinguish the target item
from past interactions. The enhanced visual representations are then used
to guide textual features in the LLM, achieving effective personalized
multimodal alignment (Sec.~\ref{method:PMA}).

\subsection{Personalized Visual Representation Learning}
\label{method:PVRL}

Previous VLMs for multimodal recommendation depend on frozen visual features trained for broad visual perception, which limits their ability to capture user-specific preferences in recommendation tasks. To overcome this limitation, we propose \textbf{P}ersonalized \textbf{V}isual \textbf{R}epresentation \textbf{L}earning (PVRL), a module that refines visual features based on each user’s historical interactions.

Let $v$ denote the image feature of the current target item, obtained from the image encoder and further projected through an MLP layer. Let $v^+$ be its augmented version generated via dropout, $v^-$ the image feature of a negative item sampled from in-batch candidates, and $v^h$ the image features of the user’s historical items. With these visual features, we perform dual contrastive learning as follows:
\begin{equation}
    \mathcal{L}_{\text{PVRL}} = \lambda_1\mathcal{L}^{v}_{\text{UCL}}(v, v^+, v^h, v^-) + \lambda_2\mathcal{L}^{v}_{\text{RCL}}(v, v^+, v^h)
\end{equation}
This dual formulation reflects the intuition that history items are not only supportive signals of user preference (positives) but also potential hard negatives that require fine-grained separation.

\subsection{Personalized Multimodal Alignment}
\label{method:PMA}

While the previous module enhances visual representations, this stage focuses on refining LLM representations for recommendation by leveraging dual contrastive learning. Furthermore, VLMs still tend to underutilize visual information in the later LLM layers~\cite{yoon2025visual}, often defaulting to textual dominance in recommendation. To address this limitation, we propose \textbf{P}ersonalized \textbf{M}ultimodal \textbf{A}lignment (PMA), which leverages personalized visual representations to guide the alignment between image and text features, ensuring that visual signals are more effectively preserved and utilized in the final recommendation.

Let $l_t$ represent the latent representation of the target item from the final LLM layers. The contrastive loss is formulated similarly to the PVRL case, but with a different anchor, $l_t$:
\begin{equation}
    \mathcal{L}_{\text{PMA}} = \lambda_1\mathcal{L}^{t}_{\text{UCL}}(l_t, v^+, v^h, v^-) + \lambda_2\mathcal{L}^{t}_{\text{RCL}}(l_t, v^+, v^h)
\end{equation}

where $\mathcal{L}^{t}_{\text{UCL}}$ treats visual historical items as positives alongside the target text, and $\mathcal{L}^{t}_{\text{RCL}}$ treats history as negatives against the target text. Importantly, the history features used here are personalized visual representations, thereby enabling vision to explicitly guide the alignment process in LLM representations. Finally,  the objective of \proposed is defined as follows:
\begin{equation}
\mathcal{L}_{\text{PerVRA}} = \mathcal{L}_{\text{PVRL}} + \mathcal{L}_{\text{PMA}}
\end{equation}

\subsection{Final Training Objective}
\label{method:overall}
$\mathcal{L}_{\text{PerVRA}}$ is combined with the following recommendation task losses $\mathcal{L}_{\text{rec}}$ and repetition penalty loss $\mathcal{L}_{\text{rp}}$.

\noindent\textbf{Reconstruction Loss.}  The reconstruction loss $\mathcal{L}_{\text{rec}}$ consists of two components.
Following \cite{Wei2024UnifiedMM}, the target output prediction term encourages the model to accurately generate the task-specific target output conditioned on the instruction and the user's interaction history.
To learn accurate user representations, we retain the standard autoregressive language modeling objective over the interaction history, referred to as History Reconstruction, which trains the model to predict historical interactions sequentially and thereby encourages faithful encoding of user preferences.

\begin{equation}
\begin{aligned}
\mathcal{L}_{\text{rec}}
=&\;
\underbrace{
-\log p\left(
y_{t} \mid T, u_n
\right)
}_{\substack{\text{target output prediction}}}
+
\underbrace{-
\log p\left(
u_n \mid T
\right)
}_{\substack{\text{history reconstruction}}}.
\end{aligned}
\end{equation}

\noindent\textbf{Repetition Penalty Loss.}  We observe that optimizing the history reconstruction objective can induce
an undesirable training dynamic, referred to as \emph{History Bias}, where the model over-assigns probability to items already present in the user’s interaction history when predicting the target recommendation.
This bias causes the generative process to collapse toward repeating past interactions, blurring the distinction between understanding historical preferences and recommending novel items. To counteract this effect, we introduce a repetition penalty loss that explicitly penalizes the probabilities assigned to historical items under the target recommendation distribution. Let $\mathcal{H}_n=\{h_1,\ldots,h_n\}$ denote the set of items in the user's interaction history. Here, $p\left(h \mid T, u_n \right)$ denotes the probability assigned to a historical item $h$ under the target recommendation distribution conditioned on the instruction $T$ and interaction sequence $u_n$.
This penalty acts as a structural constraint during training, encouraging the model
to distinguish between preference encoding and recommendation generation, and to
discourage repeated recommendations of previously consumed items.
By jointly optimizing the history reconstruction objective and the repetition-aware
penalty, the model learns user representations that capture historical interests
without overfitting the generative process to past interactions, thereby enhancing
diversity while preserving personalization and accuracy.
\begin{equation}
\mathcal{L}_{\text{rp}}
=
-\frac{1}{|\mathcal{H}_n|}
\sum_{h \in \mathcal{H}_n}
\log
\left(
1-
p\left(
h \mid T, u_n
\right)
\right).
\end{equation}

Finally, the overall training objective of \proposed is defined as:

\begin{equation}
\mathcal{L} = \mathcal{L}_{\text{{PerVRA}}} + \mathcal{L}_{\text{{rec}}} + \mathcal{L}_{\text{{rp}}}
\end{equation}

%% file: sec/4_experiments.tex
\section{Experiments}
\label{others}
We next present an extensive experimental result and analysis of \proposed, focusing on the following key research questions:
\begin{itemize}[itemsep=-0.1em, topsep=0.0em, leftmargin=*]
    \item (RQ1) Does \proposed enhance personalized multimodal sequential recommendation, and how well does it generalize across diverse benchmarks?
    \item (RQ2) Does \proposed improve the performance on diverse personalized multimodal recommendation tasks?
    \item (RQ3)  How does model performance vary when combining personalized visual representation learning with personalized multimodal alignment?
    \item (RQ4) To what extent do the recommendation gains of \proposed depend on the visual content of users' interacted items?
    \item (RQ5) How does the embedding space evolve after applying personalized visual representation learning?
\end{itemize}

In Sec.~\ref{exp:analyses}, we conduct additional analyses on the impact of naive vision encoder tuning strategies and potential gradient interference between UCL and RCL.

\subsection{Setup}

\noindent\textbf{Dataset.}
We utilized multiple publicly available datasets to evaluate the personalized recommendation performance of our model. The primary datasets include the Amazon review dataset~\citep{Ni2019JustifyRec}, the H\&M fashion dataset~\citep{HMDataset2022}, which emphasizes item images, and, for broader experimentation, the Netflix~\citep{Wei2024LLMRec} and Book-Crossing~\citep{ziegler2005improving,kaggle_book_recommendation_dataset} datasets. For the Amazon dataset, we combined the Baby, Beauty, Clothing, Grocery, Sports, and Toys domains, while single-domain experiments were conducted using only the Beauty domain. The H\&M fashion dataset is particularly suitable for experiments leveraging image information due to the importance of item images. Across all datasets, training items were limited to those with at least five interaction records. We provide additional details in \cref{statstics}.

\noindent\textbf{Implementation Details.}
We implement our framework using UniMP~\citep{Wei2024UnifiedMM} as the backbone. The visual encoder is CLIP’s ViT-L~\citep{radford2021learning} followed by an MLP, while the LLM is a 3B instruction-tuned large language model~\citep{instruct2023}. See \cref{implementation} for more details. The source code will be made publicly available upon publication.

\noindent\textbf{Personalized Multimodal Recommendation Tasks.}
To comprehensively evaluate the capabilities of our model, we follow UniMP~\cite{Wei2024UnifiedMM} and conduct experiments across diverse recommendation tasks: personalized sequential recommendation, multimodal search, multimodal selection, explanation generation, and preference prediction. These tasks collectively assess the model’s ability to capture user preferences, model temporal dynamics, generate explanations, align recommendations with user choices, and return relevant results to queries. Detailed task descriptions are provided in \cref{task}.

\begin{table}[t]
\centering
\caption{Performance Comparison on Sequential Recommendation on Amazon Reviews.}
\vspace{-3mm}
\label{tab:seq_rec}
\scalebox{0.65}{
\begin{tabular}{ccccccc}
\toprule
             & HR@3          & NDCG@3        & MRR@3         & HR@5          & NDCG@5         & MRR@5           \\ \toprule
GRU4Rec~\cite{hidasi2016gru4rec} & 0.013          & 0.010          & 0.008          & 0.020          & 0.012           & 0.009          \\
SASRec~\cite{kang2018self} & 0.018          & 0.012          & 0.010          & 0.027          & 0.017           & 0.012          \\
S$^{3}$-Rec~\cite{zhou2020s3rec} & 0.020          &  0.014          & 0.013          & 0.031          & 0.019           & 0.015          \\  \midrule
BERT4Rec~\cite{sun2019bert4rec} & 0.012          & 0.009          & 0.007          & 0.019          & 0.012           & 0.010          \\
UniSRec~\cite{hou2022unisrec} & 0.020          & 0.014          & 0.013          & 0.028          & 0.019           & 0.015          \\ \midrule
VBPR~\cite{He2016VBPR} & 0.011          & 0.008          & 0.007          & 0.018          & 0.010           & 0.008          \\
CausalRec~\cite{qiu2021causalrec} & 0.014          & 0.010          & 0.008          & 0.022          & 0.014           & 0.012          \\
MMGCL~\cite{yi2022mmgcl} & 0.015          & 0.011          & 0.009          & 0.024          & 0.015           & 0.013          \\
MMSSL~\cite{wei2023mmssl} & 0.018          & 0.013          & 0.011          & 0.028          & 0.019           & 0.016          \\  \midrule
P5~\cite{geng2022recommendation} & 0.008          & 0.005          & 0.004          & 0.012          & 0.007           & 0.006          \\
VIP5$^{+}$~\cite{geng2023vip5} & 0.017          & 0.012          & 0.010          & 0.026          & 0.016           & 0.012          \\
UniMP~\cite{Wei2024UnifiedMM} & 0.043         & 0.030          & 0.026         & 0.069          &  0.042         & 0.032             \\
MQL4GRec~\cite{zhai2025multimodal} & 0.044         & 0.031          & 0.026         & 0.064          &  0.039         & 0.031             \\
MMM4Rec~\cite{fan2025towards} & 0.046         & 0.027          & 0.020         & 0.073          &  0.038         & 0.026             \\ \midrule
Ours         & \textbf{0.052} & \textbf{0.040} & \textbf{0.035} & \textbf{0.080} & \textbf{ 0.051} & \textbf{0.041} \\ \bottomrule
\end{tabular}}
\label{tab:1}
\vspace{-3mm}
\end{table}

\begin{table}[t]
\centering
\small
\caption{Performance Comparison on Sequential Recommendation across Benchmarks.}
\vspace{-3mm}
\label{tab:multi}

\begin{tabular}{ccccc}
\toprule
 & \multicolumn{2}{c}{Netflix} & \multicolumn{2}{c}{H\&M} \\
\cmidrule(lr){2-3}\cmidrule(lr){4-5}
 & HR@5 & NDCG@5 & HR@5 & NDCG@5 \\
\midrule
UniMP      & 0.163 & 0.115 & 0.077 & 0.055 \\
MQL4GRec      & 0.088 & 0.055 & 0.024 & 0.016 \\
MMM4Rec      & 0.084 & 0.043 & 0.028 & 0.016 \\
\midrule
Ours       & \textbf{0.173} & \textbf{0.121} & \textbf{0.087} & \textbf{0.060} \\
\midrule[\heavyrulewidth]
 & \multicolumn{2}{c}{Book} & \multicolumn{2}{c}{Amazon Beauty} \\
\cmidrule(lr){2-3}\cmidrule(lr){4-5}
 & HR@5 & NDCG@5 & HR@5 & NDCG@5 \\
\midrule
UniMP      & 0.119 & 0.072 & 0.062 & 0.037 \\
MQL4GRec      & 0.058 & 0.028 & 0.084 & 0.063 \\
MMM4Rec      & 0.102 & 0.054 & 0.052 & 0.036 \\
\midrule
Ours       & \textbf{0.130} & \textbf{0.084} & \textbf{0.130} & \textbf{0.115} \\
\bottomrule
\end{tabular}
\label{tab:2}
\vspace{-4mm}
\end{table}

\subsection{Performance Comparison}

\noindent\textbf{Results on sequential recommendation across datasets (RQ1).}
Tables~\ref{tab:1} and~\ref{tab:2} summarize performance comparisons
on sequential recommendation across benchmarks. Compared with UniMP,
a strong multi-task VLM-based recommendation backbone, \proposed consistently improves performance across all evaluated benchmarks and metrics. It further outperforms two recent multimodal sequential recommendation models, MQL4GRec~\citep{zhai2025multimodal} and MMM4Rec~\citep{fan2025towards}, on every evaluated dataset.
These results confirm the effectiveness and generalizability of our
personalized visual representation alignment in sequential recommendation
tasks.

\noindent\textbf{Results on diverse recommendation tasks (RQ2).}
Table~\ref{tab:multi_task} compares UniMP-based multi-task recommendation performance across multimodal search, selection, explanation generation, and preference prediction. \proposed achieves substantial gains in multimodal search and selection, which rely heavily on multimodal signals, while performing comparably on explanation generation and preference prediction, which are mainly text-driven. These results show that \proposed improves the use of visual cues without degrading text-oriented performance or increasing inference costs.

\begin{table}[t]
\centering
\caption{Performance comparison on personalized multimodal tasks using the Amazon Reviews dataset.}
\vspace{-3mm}
\label{tab:multi_task}
\small
\setlength{\tabcolsep}{2pt}
\renewcommand{\arraystretch}{1.05}

\resizebox{\linewidth}{!}{%
\begin{tabular}{lcccccc}
\toprule
\multicolumn{7}{c}{\textbf{Personalized Multimodal Search}} \\
\midrule
Model & HR@3 & NDCG@3 & MRR@3 & HR@5 & NDCG@5 & MRR@5 \\
\midrule
UniMP & 0.135 & 0.105 & 0.094 & 0.185 & 0.125 & 0.105 \\
Ours  & \textbf{0.196} & \textbf{0.158} & \textbf{0.145}
      & \textbf{0.246} & \textbf{0.178} & \textbf{0.156} \\
\midrule

& \multicolumn{3}{c}{\textbf{Personalized Multimodal Selection}}
& \multicolumn{2}{c}{\textbf{Preference Prediction}} & \\
\cmidrule(lr){2-4} \cmidrule(lr){5-6}
Model & Recall & Precision & F1 & MAE & RMSE & \\
\midrule
UniMP & 0.650 & 0.825 & 0.727 & 0.735 & 1.236 & \\
Ours  & \textbf{0.724} & \textbf{0.901} & \textbf{0.803}
      & \textbf{0.732} & \textbf{1.230} & \\
\midrule

\multicolumn{7}{c}{\textbf{Personalized Explanation Generation}} \\
\midrule
Model & BLEU & Rouge1 & Rouge2 & RougeL & METEOR & BERTScore \\
\midrule
UniMP & 0.207 & 0.167 & 0.025 & 0.140 & 0.122 & 0.862 \\
Ours  & \textbf{0.228} & \textbf{0.168} & \textbf{0.027}
      & \textbf{0.141} & 0.122 & \textbf{0.863} \\
\bottomrule
\end{tabular}%
\vspace{-15mm}
}
\end{table}

\begin{figure*}[t]
    \centering
    \includegraphics[width=0.83\linewidth]{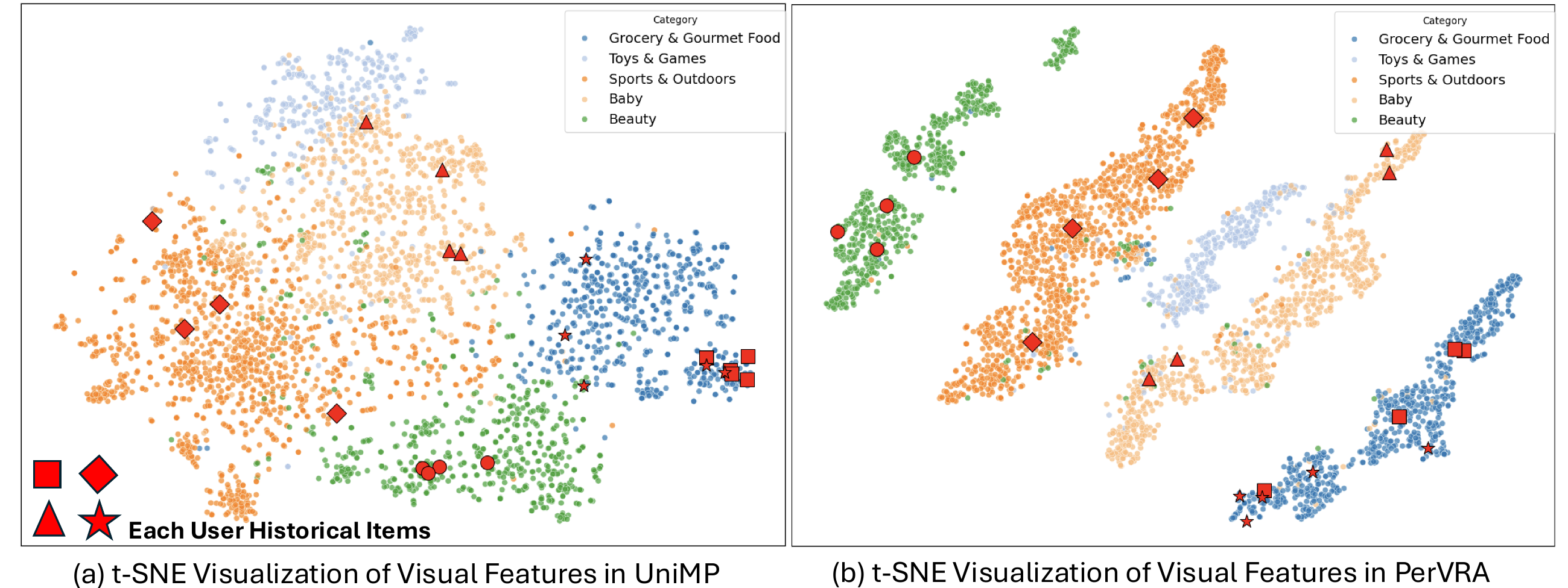}
    \vspace{-2.2mm}
    \caption{Visual Feature Visualization of UniMP and \proposed.}
    \vspace{-5mm}
    \label{fig:fig_vis}
\end{figure*}

\begin{table}[t]
\centering
\caption{Ablation Studies.}
\vspace{-3mm}
\label{tab:ablation}
\resizebox{0.9\linewidth}{!}{
\begin{tabular}{ccccccc}
\toprule
                                    & HR@5            & NDCG@5          & MRR@5           \\ \toprule
w/ InfoNCE                            & 0.065          & 0.039          & 0.027             \\
w/o PVRL                            & 0.069          & 0.041          & 0.034             \\
w/o PMA                             & 0.068          & 0.044            & 0.037 \\
w/o RCL                & 0.068          & 0.044          & 0.036             \\
w/o UCL                & 0.071          & 0.045          & 0.037             \\
w/o Repetition Penalty       & 0.080          & 0.048          & 0.038             \\ \midrule
Ours                                & \textbf{0.080} & \textbf{0.051} & \textbf{0.041}    \\ \bottomrule
\end{tabular}}
\vspace{-4mm}
\end{table}

\subsection{Ablation Studies (RQ3)}

Table~\ref{tab:ablation} presents the ablation study of each component in \proposed.
Replacing our dual personalized contrastive learning with a standard
contrastive objective (w/ InfoNCE~\cite{chen2020simple}) leads to a sharp
performance drop. Removing PVRL also degrades performance, showing the
importance of refining personalized vision features. Removing PMA similarly
reduces performance, suggesting the benefit of aligning the refined visual
features with the LLM textual representation space. Eliminating either RCL
or UCL causes notable decreases across the ranking metrics, indicating their
complementary contributions. Finally, removing the repetition penalty tends to degrade performance, and we provide a more detailed analysis of the repetition penalty in \cref{app:history_bias}. Overall, these results demonstrate the effectiveness
of each component in \proposed.

\begin{table}[t]
\centering
\small
\caption{
Performance under controlled image interventions.
Each value reports the recommendation performance under the corresponding visual condition.
}
\vspace{-3mm}
\label{tab:image_intervention_main}
\setlength{\tabcolsep}{3.5pt}
\resizebox{\columnwidth}{!}{%
\begin{tabular}{lcccccc}
\toprule
& \multicolumn{2}{c}{HR@5}
& \multicolumn{2}{c}{NDCG@5}
& \multicolumn{2}{c}{MRR@5} \\
\cmidrule(lr){2-3}
\cmidrule(lr){4-5}
\cmidrule(lr){6-7}
Visual condition
& UniMP & Ours
& UniMP & Ours
& UniMP & Ours \\
\midrule
Correct image
& 0.069 & 0.080
& 0.042 & 0.051
& 0.032 & 0.041 \\

No image
& 0.069 & 0.052
& 0.041 & 0.031
& 0.032 & 0.024 \\

Random wrong image
& 0.067 & 0.050
& 0.040 & 0.030
& 0.031 & 0.024 \\

Same-category wrong image
& 0.068 & 0.046
& 0.040 & 0.028
& 0.031 & 0.022 \\
\bottomrule
\end{tabular}%
}
\vspace{-4mm}
\end{table}

\subsection{Causal Image Intervention Analysis (RQ4)}
To test whether \proposed genuinely relies on visual content, we conduct controlled image interventions while keeping all textual inputs unchanged. As shown in Table~\ref{tab:image_intervention_main}, \proposed achieves higher performance with correct images but suffers larger degradation when images are removed or replaced with random images. Under the same-category intervention, HR@5 drops by 0.034 for \proposed versus 0.001 for UniMP. These results indicate that \proposed relies on fine-grained visual characteristics rather than merely image presence or coarse category cues, supporting the effectiveness of personalized visual representation alignment.

\subsection{Representation Space Analysis with Dual Personalized Contrastive Learning (RQ5)}

In Figure~\ref{fig:fig_1}, we analyzed the hidden space representations ($l_1, l_2, \ldots$) in VLM  recommenders, showing that \proposed yields more structured latent clusters compared to UniMP. To further examine how visual signals contribute to this alignment, we now present t-SNE visualizations of the projected vision features in Figure~\ref{fig:fig_vis}. In UniMP (Figure~\ref{fig:fig_vis}-(a)), visual features remain highly entangled across categories. In contrast, \proposed (Figure~\ref{fig:fig_vis}-(b)) produces well-separated clusters aligned with item categories. This shows that the enhanced visual features in \proposed further improve the quality of the hidden latent space through PMA, enabling more effective personalized multimodal recommendation.

\subsection{Additional Analyses}
\label{exp:analyses}
We further analyze whether naive vision encoder fine-tuning is beneficial compared to ours and whether UCL and RCL cause destructive gradient interference during joint optimization.

\begin{table}[t]
\centering
\small
\caption{Effect of Vision Encoder Training Strategies on Sequential Recommendation.}
\vspace{-3mm}
\label{tab:vi_tr}

\setlength{\tabcolsep}{3pt}

\begin{tabular}{lccc}
\toprule
& HR@5 & NDCG@5 & MRR@5 \\
\midrule
UniMP
& 0.069 & 0.042 & 0.032 \\
+ Vision Encoder Full Tuning
& 0.057 & 0.036 & 0.027 \\
+ Vision Encoder LoRA Tuning
& 0.063 & 0.039 & 0.029 \\
\midrule
Ours
& \textbf{0.080}
& \textbf{0.051}
& \textbf{0.041} \\
\bottomrule
\end{tabular}

\vspace{-1mm}
\end{table}

\noindent\textbf{The Impact of Vision Encoder Training Strategies.} We investigate whether naive fine-tuning of vision encoders improves personalized recommendation performance. We conduct an ablation study comparing different visual encoder training strategies in UniMP. We compare three variants: (1) the baseline UniMP with a frozen vision encoder, (2) UniMP with a fully trainable vision encoder, and (3) UniMP with LoRA-based vision encoder adaptation to preserve pre-trained representations while enabling limited tuning. As shown in Table~\ref{tab:vi_tr}, directly fine-tuning the vision encoder leads to degraded performance, likely because the original discriminative visual representation is distorted. The LoRA-based approach partially alleviates this issue but still falls short of our proposed method, which achieves the best overall results.
Our method outperforms all baselines without fine-tuning the vision encoder by introducing a ~\proposed{} mechanism. This design allows the model to adapt visual embeddings to user preferences while maintaining the integrity of pre-trained visual knowledge.

\begin{table}[t]
\centering
\small
\caption{
Overall gradient interaction between UCL and RCL.
Conflict rate denotes the fraction of updates with negative gradient cosine
similarity, and joint descent denotes the fraction for which the combined
gradient is a descent direction for both objectives.
}
\vspace{-3mm}
\label{tab:gradient_interaction_main}
\setlength{\tabcolsep}{7pt}

\begin{tabular}{lcc}
\toprule
Parameter group
& Conflict rate
& Joint descent \\
\midrule
PVRL projector
& 91.9\%
& \textbf{100.0\%} \\
All shared parameters
& 90.3\%
& \textbf{99.4\%} \\
\bottomrule
\end{tabular}
\vspace{-3mm}
\end{table}

\noindent\textbf{Gradient interaction between UCL and RCL.}
UCL and RCL assign opposing roles to historical items: UCL treats them as positives to form a coherent user preference space, whereas RCL uses them as hard negatives for target discrimination. To examine whether this disagreement causes harmful interference, we evaluate gradient interaction at each checkpoint and report the results aggregated over epochs 0--9. We analyze the PVRL projector, where both objectives directly shape the personalized representation, and all shared parameters. As shown in Table~\ref{tab:gradient_interaction_main}, UCL and RCL exhibit high conflict rates of 91.9\% and 90.3\%, respectively. Yet, their combined gradient remains a descent direction for both objectives in 100.0\% and 99.4\% of updates. These results indicate that the directional disagreement is largely non-destructive during joint optimization.

In the Supplementary, we provide hyperparameter sensitivity analysis (\cref{app:sensitivity}), deep-layer visual token attention analysis (\cref{app:deep_layer}), the mean and standard deviation over five random seeds (\cref{app:seeds}), computational efficiency analysis (\cref{sec:computation_analysis}), history bias analysis (\cref{app:history_bias}), generalizability analysis across different VLM backbones (\cref{app:vlm_backbones}) and smaller LLM sizes (\cref{app:smaller_llm}), robustness to missing images during training (\cref{sec:missing_image}), and qualitative results (\cref{app:qualitative}).

%% file: sec/5_conclusion.tex
\section{Conclusion}
In summary, although existing VLM-based recommenders benefit from powerful vision–language pretraining, they fall short in modeling fine-grained user preferences and fully utilizing visual signals from user histories, largely due to frozen vision encoders trained primarily for perception. To overcome these limitations, we propose \proposed, which refines personalized visual features and aligns them with textual embeddings via dual personalized contrastive learning, ensuring their effective use in multimodal recommendation.  By jointly modeling user-level preference and recommendation-level discriminability, PerVRA reshapes the multimodal embedding space toward recommendation-oriented objectives, enabling visual features to play a central role in personalization. Extensive experiments on diverse personalized recommendation tasks demonstrate that PerVRA consistently outperforms strong VLM-based baselines, while introducing no additional inference overhead. Moreover, comprehensive ablation and generalization analyses confirm that \proposed is robust across different training strategies, VLM backbones, and LLMs.

\section*{Acknowledgements} This research was supported by the Institute of Information \&communications Technology Planning \& Evaluation (IITP) grant funded by the Korea government(MSIT) (No. RS-2019-II190079, Artificial Intelligence Graduate School Program(Korea University), 1\%), the KOCCA grant (RS-2024-00345025, 10\%), the National Research Foundation of Korea(NRF) grant funded by the Korea government(MSIT)(RS-2024-00335098, 30\%; No. RS-2025-02263628, 30\%; No. RS-2024-00341514, 29\%).

%% file: sec/supple.tex
\section{Data Statistics}

\label{statstics}

\begin{table}[ht]
    \centering
    \small
    \setlength{\tabcolsep}{5pt}
    \caption{Dataset Statistics.}
    \begin{tabular}{ccccc}
    \midrule  Domain   & SubDomain & Users & Items & Interactions \\
    \midrule  Amazon         & Baby & 19,822 & 7,776 & 163,856 \\
                       & Beauty & 25,837 & 16,893 & 227,920 \\
                       & Clothing & 58,197 & 44,310 & 422,474 \\
                       & Grocery & 16,318 & 11,581 & 165,893 \\
                       & Sports & 40,358 & 24,766 & 334,238 \\
                       & Toys & 24,314 & 18,906 & 209,281 \\ \midrule
              Book     &      & 278,858 & 271,379 & 1,149,780 \\ \midrule
              H\&M     &      & 1,362,281 & 45,875 & 31,788,324 \\ \midrule
              Netflix     &      & 13,187 & 17,366 &  68,933 \\
    \midrule
    \end{tabular}
    \label{tab:statistics}
\end{table}

We evaluate our method on multiple public datasets spanning diverse recommendation domains and scales. Amazon covers six product subdomains, Book provides large-scale item recommendation data, H\&M reflects real-world fashion retail interactions, and Netflix represents video content recommendation. Table~\ref{tab:statistics} summarizes the number of users, items, and interactions for each dataset, demonstrating the diversity of our evaluation settings.

\section{Implementation Details}
\label{implementation}

We train the model for 10 epochs with a learning rate of $2e^{-4}$, batch size of 8, and gradient accumulation steps of 2. We use a cosine decay learning rate schedule with a warmup ratio of 0.01. Training is conducted on four A6000 GPUs using DeepSpeed with Hugging Face Accelerate and ZeRO Stage 2 optimization. Mixed precision training with bf16 is applied for memory efficiency.
For the loss functions, we set $\lambda_1=1.5$ and $\lambda_2=0.5$ in Equations~(5) and (6), and fix the temperature parameter $\tau$ in Equations~(3) and (4) to 0.07. The MLP in Figure~2 is implemented as a 2-layer MLP with a hidden size of 1024.
For the input modalities, we use original product images as visual inputs and item metadata, including category, title, price, ID, and brand, as textual inputs. Following UniMP~\citep{Wei2024UnifiedMM}, each item is assigned a unique vocabulary token. During evaluation, the user history is constructed from the last five interactions, and beam search with a size of 10 is used for search and recommendation tasks.
Unless otherwise specified, all quantitative performance results are averaged over five independent runs with different random seeds.

\section{Task Descriptions}
\label{task}

To evaluate the model's capabilities across different recommendation scenarios, we use five tasks defined in UniMP~\citep{Wei2024UnifiedMM}. Each task assesses a different aspect of personalized recommendation, including sequential behavior modeling, preference estimation, explanation generation, candidate selection, and personalized search.

\begin{itemize}[itemsep=-0.1em, topsep=0.0em, leftmargin=*]
    \item \textbf{Sequential Recommendation} predicts the next item based on a user's historical interaction sequence, evaluating the model's ability to capture temporal preference patterns.

    \textit{Prompt:} ``recommendation: What is the next item recommended to the user?''

    \item \textbf{Preference Prediction} estimates a user's preference for a given item based on explicit or implicit feedback.

    \textit{Prompt:} ``What is the rating and explanation for the item?''

    \item \textbf{Explanation Generation} generates natural language explanations for recommended items, assessing personalized reasoning ability.

    \textit{Prompt:} ``What is the rating and explanation for the item?''

    \item \textbf{Selection} identifies the most suitable item for a user from a set of candidates.

    \textit{Prompt:} ``selection: Can you select the suitable item from above for the user?''

    \item \textbf{Search} retrieves relevant items for a user query based on the user's history.

    \textit{Prompt:} ``search: Query: \{query\} What is the related item ID to the query based on the history?''
\end{itemize}

\section{Sensitivity Analysis}
\label{app:sensitivity}

We study how architectural and loss-design choices affect the performance of our~\proposed{} framework. Specifically, we vary (a) the number of MLP layers for projecting image features, (b) the loss weights $\lambda_1$ and $\lambda_2$ for $\mathcal{L}_{\text{UCL}}$ and $\mathcal{L}_{\text{RCL}}$, and (c) the temperature $\tau$ in Equation~(3) and Equation~(4).

\noindent\textbf{Effect of MLP Depth.}
Table~\ref{tab:sensitivity}(a) shows that a 2-layer MLP performs best across all metrics, outperforming the 1- and 3-layer variants. This suggests that moderate depth is sufficient to capture user-specific visual semantics while preserving stable multimodal alignment. A 1-layer MLP tends to underfit, whereas a 3-layer MLP may introduce excessive nonlinearity that harms alignment and generalization.

\noindent\textbf{Effect of Loss Weight Parameters.}
In Table~\ref{tab:sensitivity}(b), $\lambda_1 = 1.5$ and $\lambda_2 = 0.5$ achieve the best performance, indicating that emphasizing $\mathcal{L}_{\text{UCL}}$ helps form a coherent user preference space, while a smaller $\mathcal{L}_{\text{RCL}}$ weight maintains fine-grained discrimination without disrupting preference consistency. When $\lambda_2$ dominates, the model over-separates history items, degrading recommendation performance.

\noindent\textbf{Effect of Temperature Parameter.}
Table~\ref{tab:sensitivity}(c) shows that $\tau=0.07$ yields the best results. Too low a temperature (e.g., 0.05) over-sharpens similarities and can cause instability, while higher values (e.g., 0.1) overly smooth the distribution and reduce discriminability. Overall, $\tau=0.07$ offers the best trade-off between preference consistency and discrimination.

\begin{table}[t]
\centering
\caption{Sensitivity Analysis on (a) the Number of MLP Layers, (b) Loss-Weight Parameters, and (c) Temperature on
the Amazon Dataset Under the Sequential Recommendation Task.
}
\label{tab:sensitivity}
\begin{tabular}{cccc}
\toprule
\multicolumn{4}{c}{\textbf{(a) Effect of MLP Depth}} \\
\midrule
\textbf{\#Layers} & \textbf{HR@5} & \textbf{NDCG@5} & \textbf{MRR@5} \\
\midrule
1-Layer & 0.062 & 0.038 & 0.031 \\
2-Layer & \textbf{0.080} & \textbf{0.051} & \textbf{0.041} \\
3-Layer & 0.060 & 0.035 & 0.028 \\
\midrule[\heavyrulewidth]
\multicolumn{4}{c}{\textbf{(b) Effect of Loss Weight Parameters}} \\
\midrule
\textbf{($\lambda_1$, $\lambda_2$)} & \textbf{HR@5} & \textbf{NDCG@5} & \textbf{MRR@5} \\
\midrule
(0.5, 1.5) & 0.052 & 0.037 & 0.032 \\
(1.5, 1.0) & 0.069 & 0.041 & 0.032 \\
(1.5, 0.5) & \textbf{0.080} & \textbf{0.051} & \textbf{0.041} \\
(2.0, 1.0) & 0.073 & 0.043 & 0.034 \\
(2.0, 2.0) & 0.045 & 0.034 & 0.031 \\
\midrule[\heavyrulewidth]
\multicolumn{4}{c}{\textbf{(c) Effect of Temperature}} \\
\midrule
\textbf{$\tau$} & \textbf{HR@5} & \textbf{NDCG@5} & \textbf{MRR@5} \\
\midrule
0.05 & 0.051 & 0.035 & 0.030 \\
0.07 & \textbf{0.080} & \textbf{0.051} & \textbf{0.041} \\
0.1  & 0.073 & 0.047 & 0.038 \\
\bottomrule
\end{tabular}

\end{table}

\section{Deep-Layer Visual Token Attention Analysis}
\label{app:deep_layer}

\begin{table}[t]
\centering
\caption{Comparison of visual contribution and attention statistics between UniMP and PerVRA.}
\label{tab:visual_analysis}

\resizebox{\linewidth}{!}{%
\begin{tabular}{lcc}
\toprule
\textbf{Metric} & UniMP & Ours \\
\midrule
Visual Contribution (Final Query) & 0.041 & \textbf{0.061 (+48.8\%)} \\

Visual Contribution (All Text) & 0.034 & \textbf{0.052 (+52.9\%)} \\

Attention Concentration (Final Query) & 0.164 & \textbf{0.177 (+7.9\%)} \\

Maximum Attention (Final Query) & 0.111 & \textbf{0.122 (+9.9\%)} \\
\bottomrule
\end{tabular}
}
\end{table}

We conduct layer-wise visual cross-attention probing on the same test instances for UniMP and \proposed, focusing our analysis on the last eight LLM layers. At each of these layers, we measure the gated visual contribution ratio, which accounts for both the magnitude of the visual update and the learned cross-attention gate. This ratio measures the magnitude of the gated visual update relative to the incoming LLM representation. For each test instance, we average each metric across the last eight layers. As shown in Table~\ref{tab:visual_analysis}, compared with UniMP, \proposed increases the visual contribution ratio from 0.041 to 0.061 at the final recommendation query, corresponding to a 48.8\% relative improvement. The improvement is also observed across all post-image text tokens, increasing from 0.034 to 0.052 (+52.9\%). Moreover, \proposed produces a larger visual contribution than UniMP for 84.99\% of test instances at the final query and for 99.83\% of test instances when averaged across all post-image text tokens.

At the final recommendation query, \proposed also increases attention concentration by 7.9\% and maximum visual-latent attention by 9.9\%, indicating a more selective allocation of visual attention during the final recommendation decision. Although the increase in visual contribution is not observed at every individual layer, \proposed exhibits a substantially larger visual contribution when averaged across the last eight LLM layers. These results provide evidence that the improved recommendation accuracy of \proposed is accompanied by a stronger contribution of visual information to the final recommendation, consistent with the intended role of PMA.

\section{Robustness Analysis: Consistent Performance Across Multiple Seeds}
\label{app:seeds}

We conduct additional experiments using five random seeds. Table~\ref{tab:mean} demonstrates that our proposed PerVRA framework achieves consistent and stable improvements over the UniMP baseline. Specifically, PerVRA achieves a higher mean and a lower standard deviation than UniMP on all metrics, indicating more stable performance across random seeds. The analysis clearly confirms that the reported performance is not dependent on any particular seed.

\begin{table}[h]
\centering
\small
\caption{Comparison of Mean $\pm$ Std Across 5 Random Seeds.}
\label{tab:mean}

\begin{tabular}{ccc}
\toprule
& UniMP (Baseline) & PerVRA (Ours) \\
\midrule
HR@5   & 0.0692 $\pm$ 0.0062 & 0.0800 $\pm$ 0.0046 \\
NDCG@5 & 0.0412 $\pm$ 0.0048 & 0.0511 $\pm$ 0.0022 \\
MRR@5  & 0.0321 $\pm$ 0.0047 & 0.0418 $\pm$ 0.0022 \\
\bottomrule
\end{tabular}

\end{table}

\section{Computation Efficiency Analysis}
\label{sec:computation_analysis}

Although \proposed introduces four additional contrastive loss terms, the computational cost does not increase fourfold because the User-oriented (UCL) and Recommendation-oriented (RCL) objectives share the same similarity matrices within each modality. Consequently, the additional complexity is limited to approximately $\mathcal{O}((BH + B^2)D)$, where $B$ denotes the number of negative items (batch size), $H$ represents the length of user history, and $D$ is the feature dimension. In our experiments, we adopted specific values of $H=5$, $B=8$, and $D=2560$, keeping this overhead minimal. Furthermore, the added 2-layer MLP for visual projection is lightweight compared to the LLM backbone. Crucially, these auxiliary modules are applied only during training and are discarded at inference, ensuring that PerVRA incurs no additional computational cost during deployment.

Empirically, we validated this efficiency by measuring wall-clock training times on 4 $\times$ NVIDIA A6000 GPUs over 10 epochs. \textbf{PerVRA required 1 hour 25 minutes compared to the baseline UniMP's 1 hour 18 minutes}, representing a marginal increase of approximately 9.0\%. Given the significant performance gains observed across diverse tasks, we conclude that this slight increase in training cost is highly justifiable relative to the substantial improvements in recommendation accuracy.

\begin{table}[t]
\centering
\small
\caption{Effect of history length on History Bias@10.}
\label{tab:history_bias}
\begin{tabular}{lccc}
\toprule
Model & $N=3$ & $N=5$ & $N=8$ \\
\midrule
UniMP & 0.279 & 0.321 & 0.418 \\
Ours & \textbf{0.191} & \textbf{0.190} & \textbf{0.192} \\
\bottomrule
\end{tabular}
\end{table}

\section{Analysis of History Bias}
\label{app:history_bias}

We define History Bias@10 as the ratio of historical items appearing
in the top-10 recommendation results. As shown in
Table~\ref{tab:history_bias}, UniMP exhibits increasing History
Bias@10 as the history length grows from $N=3$ to $N=8$
$(0.279, 0.321, 0.418)$, indicating that longer
histories make the baseline more prone to repeating past interactions.
In contrast, \proposed maintains a consistently low bias level
$(0.191, 0.190, 0.192)$ across different history lengths. This stability
comes from the repetition penalty loss in Equation~(9), which penalizes
the probability assigned to historical items and counteracts the
increased repetition tendency as the history set becomes larger.

\section{Generalizability to Other VLM Backbones}
\label{app:vlm_backbones}
While the primary implementation of the PerVRA framework utilizes UniMP—which adopts a Flamingo-based architecture-we explore other VLM architectures with Qwen2.5VL~\citep{bai2025qwen25vl}, a VLM characterized by a fundamentally different structural design and pre-training alignment properties compared to the Flamingo-based UniMP. We replace the Flamingo-based VLM component in the UniMP framework with Qwen2.5-VL while retaining the same recommendation data formulation and training protocol. As observed in Table~\ref{tab:qwen_results}, applying PerVRA to Qwen2.5VL results in consistent performance improvements across all metrics.

\begin{table}[t]
    \centering
    \small
    \caption{{Performance Comparison with Qwen2.5VL.}}
    \vspace{-3mm}
    \label{tab:qwen_results}
    \begin{tabular}{lccc}
    \toprule
        Method & HR@5 & NDCG@5 & MRR@5 \\
        \hline
        Qwen2.5VL + UniMP & 0.037 & 0.019 & 0.015 \\
        Qwen2.5VL + PerVRA & \textbf{0.043} & \textbf{0.028} & \textbf{0.017} \\ \bottomrule
    \end{tabular}
    \vspace{-2mm}
\end{table}

\begin{table}[t]
    \centering
    \small
    \caption{{Performance Comparison with 1B LLM.}}
    \vspace{-3mm}
    \label{tab:1b}
    \begin{tabular}{lccc}
    \toprule
        Model & HR@5 & NDCG@5 & MRR@5 \\
        \hline
        UniMP-1B & 0.040 & 0.023 & 0.018 \\
        PerVRA-1B & \textbf{0.069} & \textbf{0.042} & \textbf{0.034} \\ \bottomrule
    \end{tabular}
    \vspace{-3mm}
\end{table}

\section{Generalizability to Smaller LLM Sizes}
\label{app:smaller_llm}
We conduct an additional experiment applying PerVRA to a 1B parameter LLM~\citep{mosa2023}, which is significantly smaller than the 3B model used in the main paper. As shown in the additional results (Table~\ref{tab:1b}), PerVRA achieves remarkable performance gains over the UniMP baseline even on the 1B model. These relative improvements are consistent with the gains observed in the 3B model experiments. This empirically suggests that PerVRA's effectiveness is driven by its personalized alignment mechanism rather than model scale.

\section{Robustness to Missing Images during Training}
\label{sec:missing_image}

In the image intervention analysis of the main paper (\cref{tab:image_intervention_main}), all models are trained with complete item images, and \proposed{} degrades more than UniMP when images are removed at test time because it relies on fine-grained visual content.
In real-world catalogs, however, item images may also be missing or unavailable during training.
To examine this setting, we train UniMP and \proposed{} with only half of the item images and evaluate them under two conditions: (1) multimodal evaluation, where all item images are available, and (2) text-only evaluation, where images are excluded.
In missing-modality scenarios, it is desirable for a model to maintain performance comparable to the full-modality setting.

As shown in Table~\ref{tab:missing_image}, on H\&M, where visual information is critical for recommendation, UniMP suffers a substantial drop under text-only evaluation (HR@5 from 0.064 to 0.054), whereas \proposed{} maintains its performance (0.078 and 0.079).
Similar trends are observed on Amazon Reviews.
Consequently, \proposed{} outperforms UniMP under text-only evaluation on both datasets.
We attribute this robustness to PMA, which aligns textual latents with personalized visual features so that the textual inputs encode visual cues and sustain strong performance even under incomplete visual information.

\begin{table}[t]
\centering
\small
\caption{Robustness when only half of the item images are provided during training. Multimodal: evaluation with all item images. Text-only: evaluation without images.}
\label{tab:missing_image}
\setlength{\tabcolsep}{2.8pt}
\begin{tabular}{llcccc}
\toprule
& & \multicolumn{2}{c}{UniMP} & \multicolumn{2}{c}{\proposed{} (Ours)} \\
\cmidrule(lr){3-4}\cmidrule(lr){5-6}
Dataset & Evaluation & HR@5 & NDCG@5 & HR@5 & NDCG@5 \\
\midrule
\multirow{2}{*}{H\&M}   & Multimodal & 0.064 & 0.043 & 0.078 & 0.054 \\
                        & Text-only  & 0.054 & 0.033 & 0.079 & 0.053 \\
\midrule
\multirow{2}{*}{Amazon} & Multimodal & 0.058 & 0.028 & 0.073 & 0.042 \\
                        & Text-only  & 0.047 & 0.026 & 0.074 & 0.045 \\
\bottomrule
\end{tabular}
\end{table}

\section{Qualitative Results}
\label{app:qualitative}

\begin{figure*}[!t]
    \centering
    \setlength{\abovecaptionskip}{2pt}
    \setlength{\belowcaptionskip}{-4pt}

    \begin{subfigure}{1\columnwidth}
        \centering
        \includegraphics[width=\linewidth]{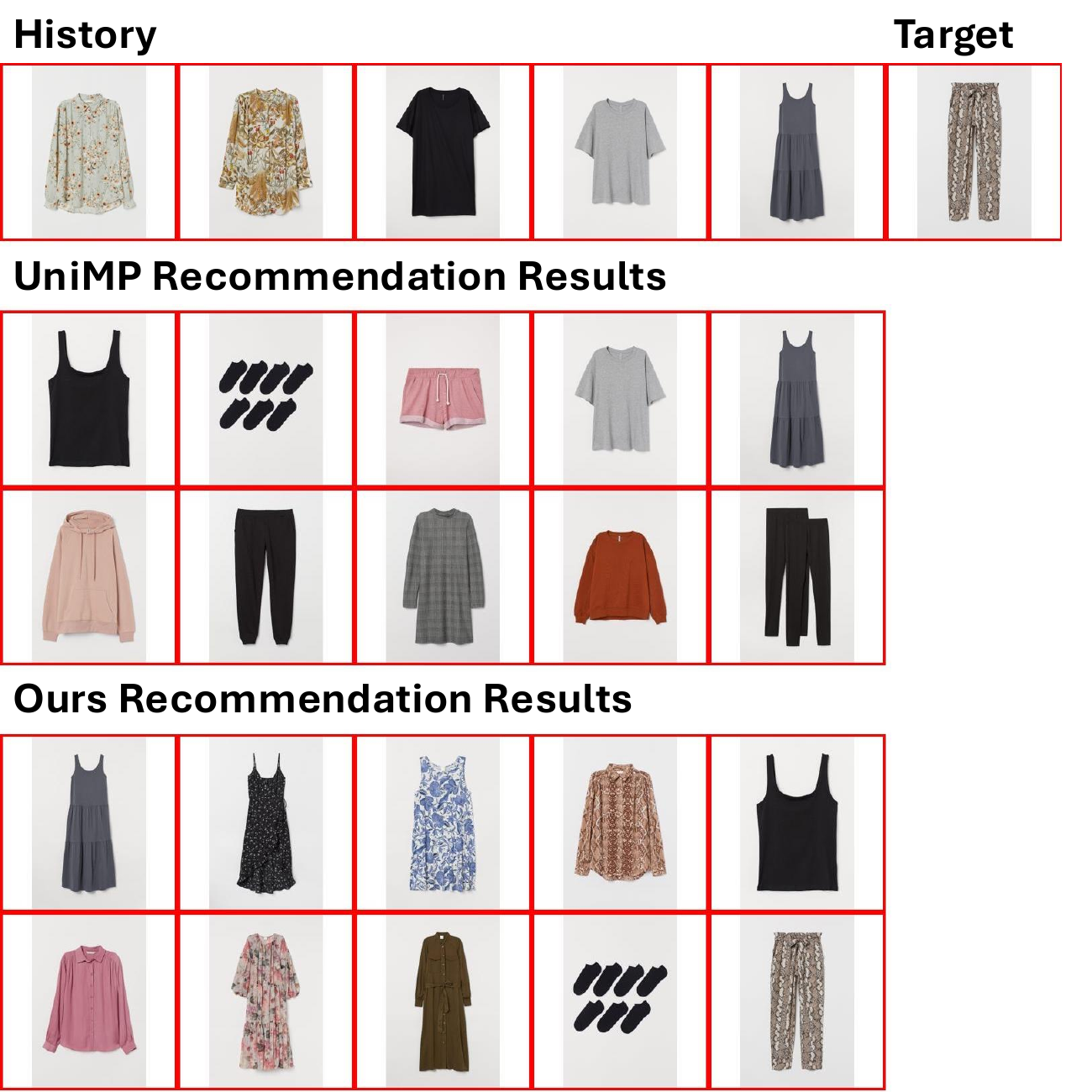}
        \caption{H\&M Hit}
        \label{fig:qr_hm}
    \end{subfigure}
    \hfill
    \begin{subfigure}{1\columnwidth}
        \centering
        \includegraphics[width=\linewidth]{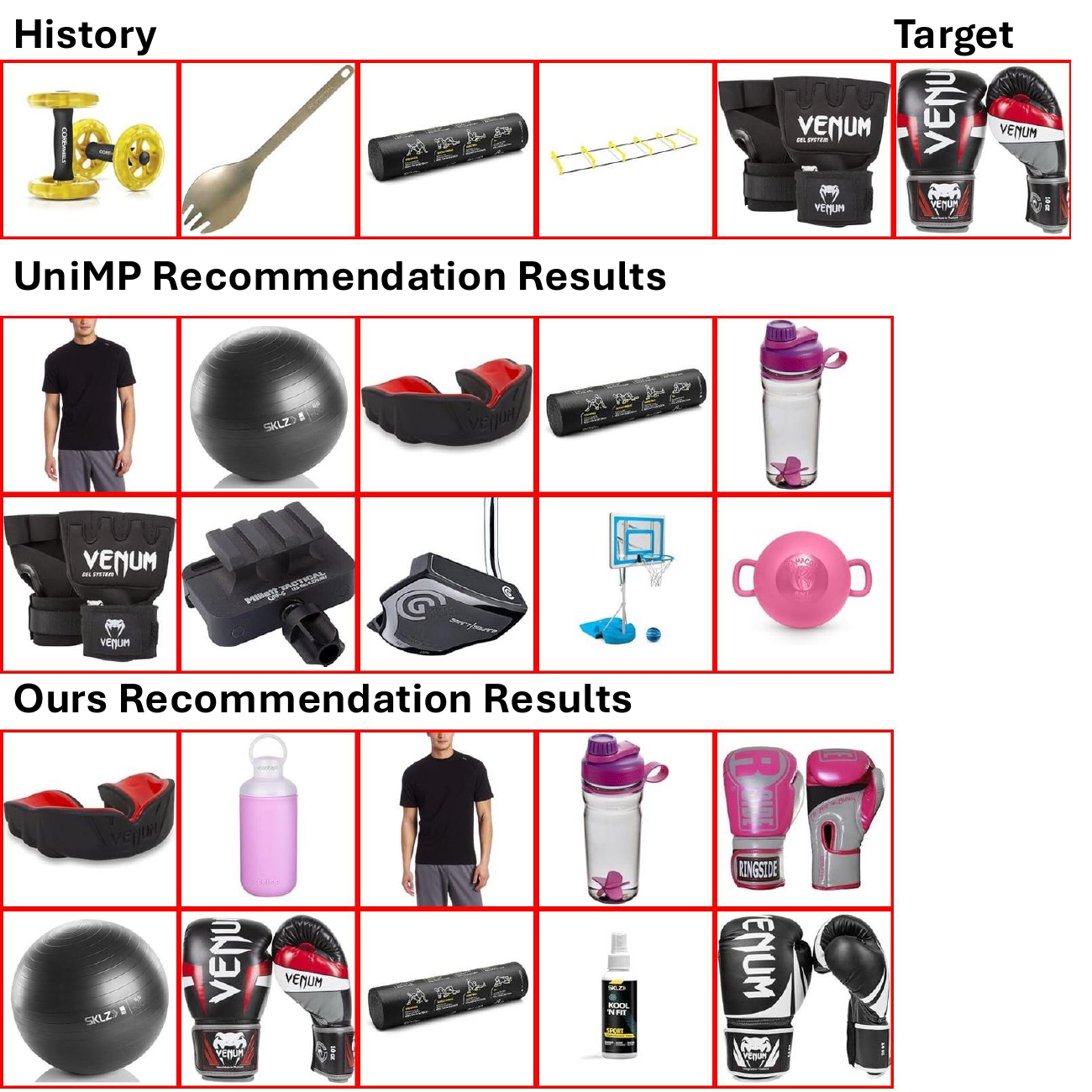}
        \caption{Amazon Hit}
        \label{fig:qr_amazon}
    \end{subfigure}

    \begin{subfigure}{1\columnwidth}
        \centering
        \includegraphics[width=\linewidth]{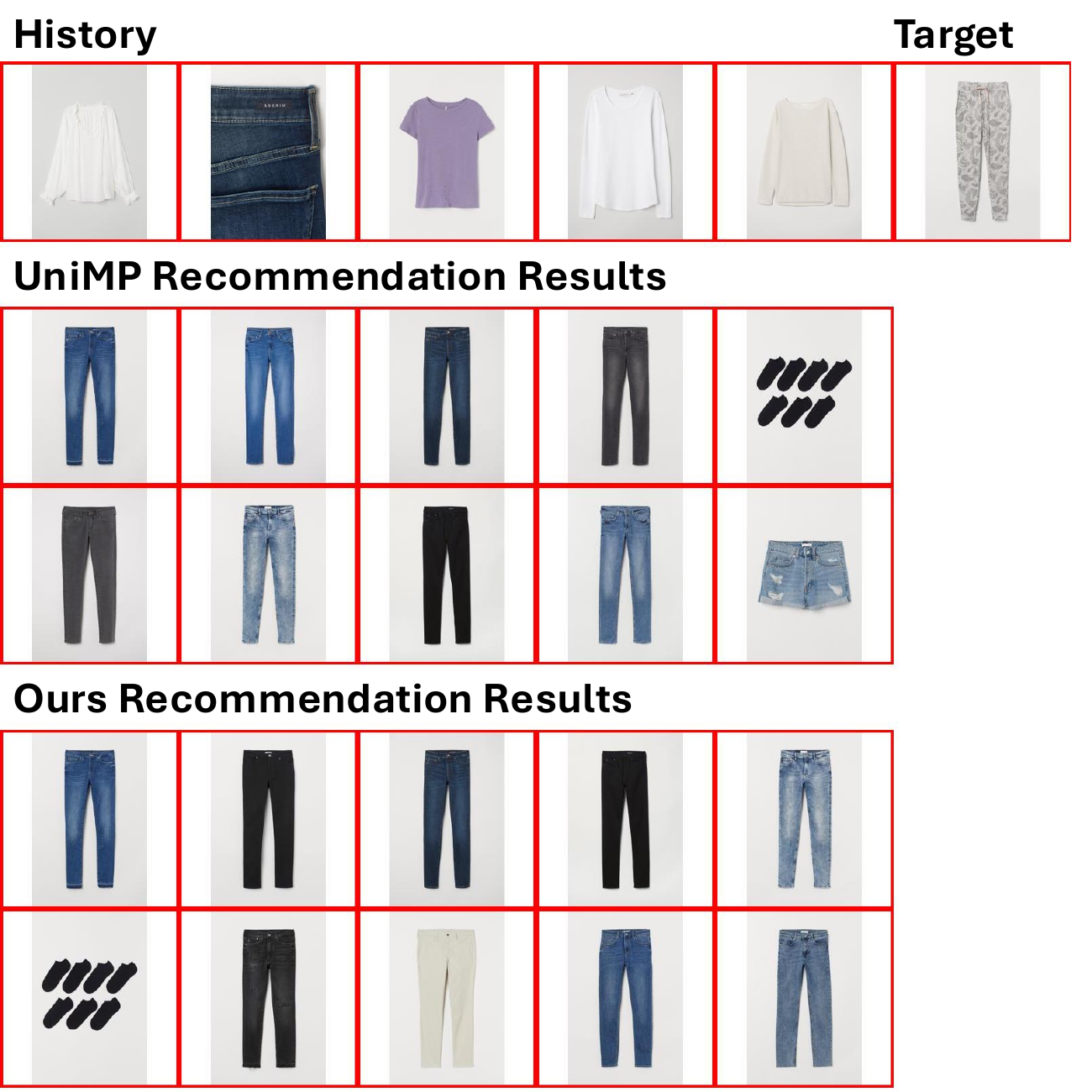}
        \caption{H\&M Miss}
        \label{fig:qr_hm_m}
    \end{subfigure}
    \hfill
    \begin{subfigure}{1\columnwidth}
        \centering
        \includegraphics[width=\linewidth]{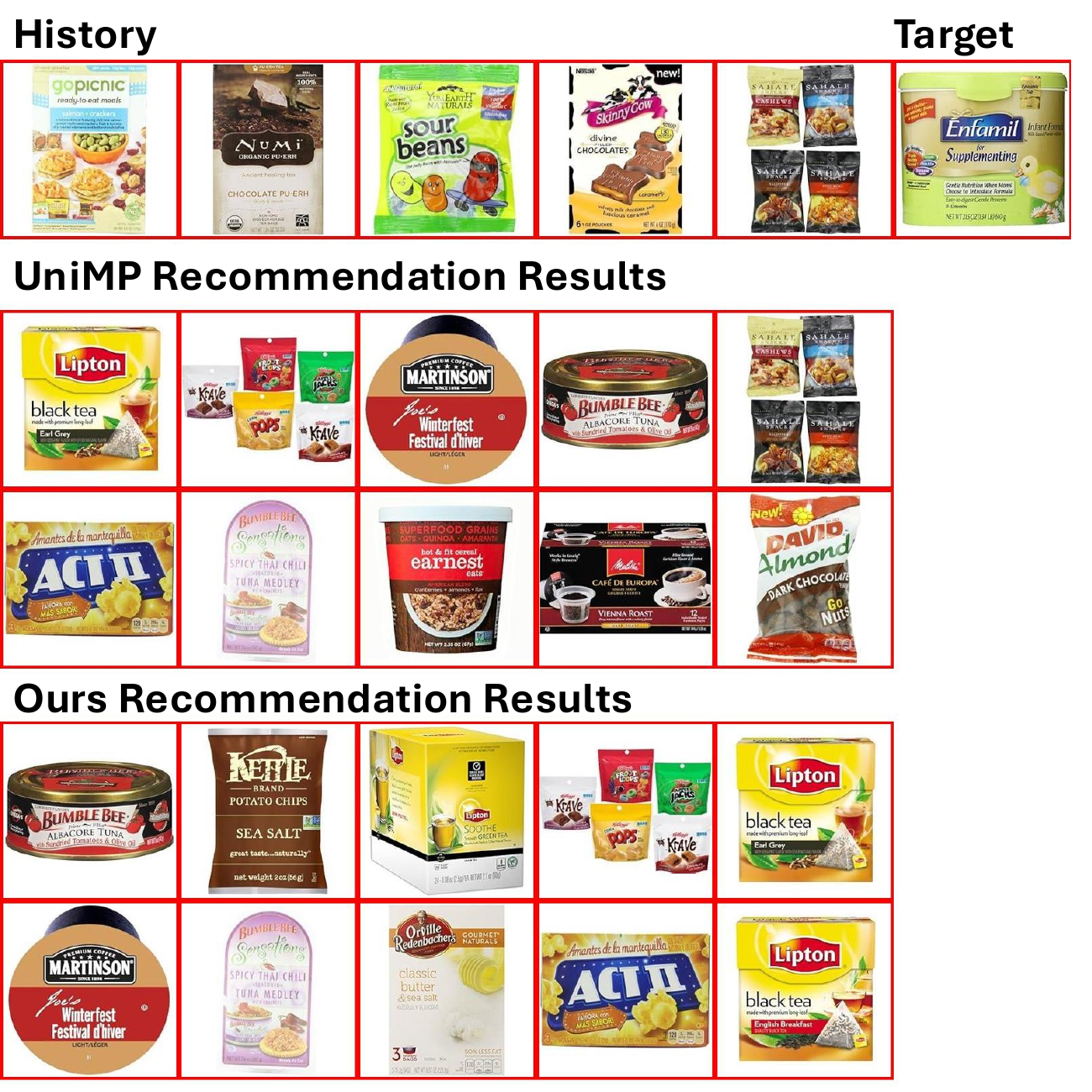}
        \caption{Amazon Miss}
        \label{fig:qr_amazon_m}
    \end{subfigure}

    \caption{Qualitative results.}
    \label{exp:qual}
\end{figure*}

To further analyze the recommendation performance of our model, we present qualitative results on the H\&M and Amazon datasets in Figures~\ref{fig:qr_hm} and \ref{fig:qr_amazon}, respectively.

In each example, the first row presents the user's history items and target item, while the following rows compare the top-10 recommendations from the baseline model and our model, with each top-10 list arranged as two rows of five items.

From the visualizations, it can be observed that our model consistently recommends items that are more visually and semantically aligned with the user's history and target items compared to the baseline. For instance, in Figure~\ref{fig:qr_hm} (H\&M dataset), the items recommended by our model capture finer details of style and category preferences demonstrated in the history, while the baseline recommendations appear less relevant. A similar pattern is observed in Figure~\ref{fig:qr_amazon} (Amazon dataset), where our model's recommendations closely match the attributes of the target item, demonstrating improved personalization and contextual understanding. We note that Figure~\ref{fig:qr_hm_m} and Figure~\ref{fig:qr_amazon_m} represent miss cases. In Figure~\ref{fig:qr_hm_m}, the user’s history consists mostly of single-color fashion items, whereas the target item features more vibrant and diverse colors. In this case, the visual information may have been less helpful for making the recommendation.

These qualitative results confirm that our approach can effectively leverage user history to generate more accurate and contextually appropriate recommendations compared to baseline methods.

%% file: main.bib
@inproceedings{He2016VBPR,
  author    = {He, Ruining and McAuley, Julian},
  title     = {{VBPR}: Visual {Bayesian} Personalized Ranking from Implicit Feedback},
  booktitle = {Proceedings of the AAAI Conference on Artificial Intelligence},
  volume    = {30},
  number    = {1},
  pages     = {144--150},
  year      = {2016}
}

@inproceedings{Pan2022MMMeta,
  author    = {Pan, Xingyu and Chen, Yushuo and Tian, Changxin and Lin, Zihan and Wang, Jinpeng and Hu, He and Zhao, Wayne Xin},
  title     = {Multimodal Meta-Learning for Cold-Start Sequential Recommendation},
  booktitle = {Proceedings of the 31st ACM International Conference on Information and Knowledge Management (CIKM)},
  pages     = {3421--3430},
  year      = {2022}
}

@inproceedings{Liang2023MMMLP,
  author    = {Liang, Jiahao and Zhao, Xiangyu and Li, Muyang and Zhang, Zijian and Wang, Wanyu and Liu, Haochen and Liu, Zitao},
  title     = {{MMMLP}: Multi-Modal Multilayer Perceptron for Sequential Recommendations},
  booktitle = {Proceedings of the ACM Web Conference 2023},
  pages     = {1109--1117},
  year      = {2023}
}

@article{Zhang2024Multimodal,
  author    = {Zhang, Lingzi and Zhou, Xin and Zeng, Zhiwei and Shen, Zhiqi},
  title     = {Multimodal Pre-Training for Sequential Recommendation via Contrastive Learning},
  journal   = {ACM Transactions on Recommender Systems},
  volume    = {3},
  number    = {1},
  pages     = {1--23},
  year      = {2024}
}

@inproceedings{kang2018self,
  author    = {Kang, Wang-Cheng and McAuley, Julian},
  title     = {Self-Attentive Sequential Recommendation},
  booktitle = {2018 IEEE International Conference on Data Mining (ICDM)},
  pages     = {197--206},
  year      = {2018},
  organization = {IEEE}
}

@article{Liu2024RecGPT4V,
  author    = {Liu, Yuqing and Wang, Yu and Sun, Lichao and Yu, Philip S.},
  title     = {{Rec-GPT4V}: Multimodal Recommendation with Large Vision-Language Models},
  journal   = {arXiv preprint arXiv:2402.08670},
  year      = {2024}
}

@inproceedings{Zhou2025LVLM_MSR,
  author    = {Zhou, Peilin and Liu, Chao and Ren, Jing and Zhou, Xinfeng and Xie, Yueqi and Cao, Meng and Rao, Zhongtao and Huang, You-Liang and Chong, Dading and Liu, Junling and Kim, Jae Boum and Wang, Shoujin and Wong, Raymond Chi-Wing and Kim, Sunghun},
  title     = {When Large Vision Language Models Meet Multimodal Sequential Recommendation: An Empirical Study},
  booktitle = {Proceedings of the ACM on Web Conference 2025},
  pages     = {275--292},
  year      = {2025}
}

@inproceedings{Kim2025ImageRec,
  author    = {Kim, Kibum and Kim, Sein and Kang, Hongseok and Kim, Jiwan and Noh, Heewoong and In, Yeonjun and Yoon, Kanghoon and Oh, Jinoh and McAuley, Julian and Park, Chanyoung},
  title     = {Token-Efficient Item Representation via Images for {LLM} Recommender Systems},
  booktitle = {International Conference on Learning Representations},
  volume={2026},
  pages={92412--92437},
  year      = {2026}
}

@inproceedings{Wei2024UnifiedMM,
  author    = {Wei, Tianxin and Jin, Bowen and Li, Ruirui and Zeng, Hansi and Wang, Zhengyang and Sun, Jianhui and Yin, Qingyu and Lu, Hanqing and Wang, Suhang and He, Jingrui and Tang, Xianfeng},
  title     = {Towards Unified Multi-Modal Personalization: Large Vision-Language Models for Generative Recommendation and Beyond},
  booktitle = {International Conference on Learning Representations},
  volume={2024},
  pages={9912--9930},
  year      = {2024}
}

@inproceedings{Wang2024EHCL,
  author    = {Wang, Ke and Zhu, Yanmin and Zang, Tianzi and Wang, Chunyang and Jing, Mengyuan},
  title     = {Review-Enhanced Hierarchical Contrastive Learning for Recommendation},
  booktitle = {Proceedings of the AAAI Conference on Artificial Intelligence},
  volume    = {38},
  number    = {8},
  pages     = {9107--9115},
  year      = {2024}
}

@inproceedings{Dong2025CFR,
  author    = {Dong, Hoang V. and Fang, Yuan and Lauw, Hady W.},
  title     = {A Contrastive Framework with User, Item and Review Alignment for Recommendation},
  booktitle = {Proceedings of the Eighteenth ACM International Conference on Web Search and Data Mining},
  pages     = {117--126},
  year      = {2025}
}

@inproceedings{Ni2019JustifyRec,
  author    = {Ni, Jianmo and Li, Jiacheng and McAuley, Julian},
  title     = {Justifying Recommendations Using Distantly-Labeled Reviews and Fine-Grained Aspects},
  booktitle = {Proceedings of the 2019 Conference on Empirical Methods in Natural Language Processing and the 9th International Joint Conference on Natural Language Processing (EMNLP-IJCNLP)},
  pages     = {188--197},
  year      = {2019},
}

@article{yoon2025visual,
  title={Visual Representation Alignment for Multimodal Large Language Models},
  author={Yoon, Heeji and Jung, Jaewoo and Kim, Junwan and Choi, Hyungyu and Shin, Heeseong and Lim, Sangbeom and An, Honggyu and Kim, Chaehyun and Han, Jisang and Kim, Donghyun and others},
  journal={arXiv preprint arXiv:2509.07979},
  year={2025}
}

@inproceedings{kaduri2025s,
  title={What's in the Image? A Deep-Dive into the Vision of Vision Language Models},
  author={Kaduri, Omri and Bagon, Shai and Dekel, Tali},
  booktitle={Proceedings of the Computer Vision and Pattern Recognition Conference},
  pages={14549--14558},
  year={2025}
}

@inproceedings{chen2020simple,
  title={A Simple Framework for Contrastive Learning of Visual Representations},
  author={Chen, Ting and Kornblith, Simon and Norouzi, Mohammad and Hinton, Geoffrey},
  booktitle={International Conference on Machine Learning},
  pages={1597--1607},
  year={2020},
  organization={PMLR}
}

@inproceedings{geng2023vip5,
  author    = {Geng, Shijie and Tan, Juntao and Liu, Shuchang and Fu, Zuohui and Zhang, Yongfeng},
  title     = {{VIP5}: Towards Multimodal Foundation Models for Recommendation},
  booktitle = {Findings of the Association for Computational Linguistics: EMNLP 2023},
  pages     = {9606--9620},
  year      = {2023},
}

@incollection{Liu2023VIT,
  author    = {Haotian Liu and Chunyuan Li and Qingyang Wu and Yong Jae Lee},
  title     = {Visual Instruction Tuning},
  booktitle = {Advances in Neural Information Processing Systems},
  volume    = {36},
  pages     = {34892--34916},
  year      = {2023},
}

@incollection{Alayrac2022Flamingo,
  author    = {Jean-Baptiste Alayrac and Jeff Donahue and Pauline Luc and Antoine Miech and Iain Barr and Yana Hasson and Karel Lenc and Arthur Mensch and Katherine Millican and Malcolm Reynolds and Roman Ring and Eliza Rutherford and Serkan Cabi and Tengda Han and Zhitao Gong and Sina Samangooei and Marianne Monteiro and Jacob L. Menick and Sebastian Borgeaud and Andy Brock and Aida Nematzadeh and Sahand Sharifzadeh and Miko{\l}aj Bi{\'n}kowski and Ricardo Barreira and Oriol Vinyals and Andrew Zisserman and Kar{\'e}n Simonyan},
  title     = {Flamingo: a Visual Language Model for Few-Shot Learning},
  booktitle = {Advances in Neural Information Processing Systems},
  volume    = {35},
  pages     = {23716--23736},
  year      = {2022},
}

@article{Achiam2023GPT4,
  author    = {{OpenAI}},
  title     = {{GPT-4} Technical Report},
  journal   = {arXiv preprint arXiv:2303.08774},
  year      = {2023}
}

@techreport{Anthropic2024Claude3,
  author      = {{Anthropic}},
  title       = {The {Claude} 3 Model Family: {Opus}, {Sonnet}, {Haiku}},
  institution = {Anthropic},
  type        = {Model card},
  year        = {2024},
  month       = mar,
  note        = {\url{https://assets.anthropic.com/m/61e7d27f8c8f5919/original/Claude-3-Model-Card.pdf}}
}

@misc{HMDataset2022,
  author       = {{H\&M Group}},
  title        = {{H\&M} Personalized Fashion Recommendations},
  year         = {2022},
  howpublished = {Kaggle. \url{https://www.kaggle.com/competitions/h-and-m-personalized-fashion-recommendations}}
}

@inproceedings{Wei2024LLMRec,
  author    = {Wei, Wei and Ren, Xubin and Tang, Jiabin and Wang, Qinyong and Su, Lixin and Cheng, Suqi and Wang, Junfeng and Yin, Dawei and Huang, Chao},
  title     = {{LLMRec}: Large Language Models with Graph Augmentation for Recommendation},
  booktitle = {Proceedings of the 17th ACM International Conference on Web Search and Data Mining (WSDM)},
  pages     = {806--815},
  year      = {2024},
}

@inproceedings{radford2021learning,
  author    = {Radford, Alec and Kim, Jong Wook and Hallacy, Chris and Ramesh, Aditya and Goh, Gabriel and Agarwal, Sandhini and Sastry, Girish and Askell, Amanda and Mishkin, Pamela and Clark, Jack and Krueger, Gretchen and Sutskever, Ilya},
  title     = {Learning Transferable Visual Models From Natural Language Supervision},
  booktitle = {Proceedings of the 38th International Conference on Machine Learning},
  series    = {Proceedings of Machine Learning Research},
  pages     = {8748--8763},
  year      = {2021}
}

@misc{instruct2023,
  author       = {{Together Computer}},
  title        = {{RedPajama-INCITE-Instruct-3B-v1}},
  howpublished = {\url{https://huggingface.co/togethercomputer/RedPajama-INCITE-Instruct-3B-v1}},
  year         = {2023}
}

@misc{mosa2023,
  author       = {{MosaicML}},
  title        = {{MPT-1b-RedPajama-200b-dolly}},
  howpublished = {\url{https://huggingface.co/anas-awadalla/mpt-1b-redpajama-200b-dolly}},
  year         = {2023}
}

@inproceedings{meng2020heterogeneous,
  title={Heterogeneous Fusion of Semantic and Collaborative Information for Visually-Aware Food Recommendation},
  author={Meng, Lei and Feng, Fuli and He, Xiangnan and Gao, Xiaoyan and Chua, Tat-Seng},
  booktitle={Proceedings of the 28th ACM International Conference on Multimedia},
  pages={3460--3468},
  year={2020}
}

@article{li2023personalized,
  title={Personalized prompt learning for explainable recommendation},
  author={Li, Lei and Zhang, Yongfeng and Chen, Li},
  journal={ACM Transactions on Information Systems},
  volume={41},
  number={4},
  pages={1--26},
  year={2023},
  publisher={ACM New York, NY, USA}
}

@inproceedings{geng2022recommendation,
  title={Recommendation as Language Processing ({RLP}): A Unified Pretrain, Personalized Prompt \& Predict Paradigm ({P5})},
  author={Geng, Shijie and Liu, Shuchang and Fu, Zuohui and Ge, Yingqiang and Zhang, Yongfeng},
  booktitle={Proceedings of the 16th ACM Conference on Recommender Systems},
  pages={299--315},
  year={2022}
}

@inproceedings{deldjoo2022leveraging,
  title={Leveraging content-style item representation for visual recommendation},
  author={Deldjoo, Yashar and Di Noia, Tommaso and Malitesta, Daniele and Merra, Felice Antonio},
  booktitle={European Conference on Information Retrieval},
  pages={84--92},
  year={2022},
  organization={Springer}
}

@inproceedings{xie2022contrastive,
  title={Contrastive Learning for Sequential Recommendation},
  author={Xie, Xu and Sun, Fei and Liu, Zhaoyang and Wu, Shiwen and Gao, Jinyang and Zhang, Jiandong and Ding, Bolin and Cui, Bin},
  booktitle={2022 IEEE 38th International Conference on Data Engineering (ICDE)},
  pages={1259--1273},
  year={2022},
  organization={IEEE}
}

@misc{kaggle_book_recommendation_dataset,
  title        = {Book Recommendation Dataset},
  author       = {{Möbius}},
  howpublished = {\url{https://www.kaggle.com/datasets/arashnic/book-recommendation-dataset}},
  year         = {2023}
}

@article{bai2025qwen25vl,
  title={{Qwen2.5-VL} Technical Report},
  author={Bai, Shuai and Chen, Keqin and Liu, Xuejing and Wang, Jialin and Ge, Wenbin and Song, Sibo and Dang, Kai and Wang, Peng and Wang, Shijie and Tang, Jun and Zhong, Humen and Zhu, Yuanzhi and Yang, Mingkun and Li, Zhaohai and Wan, Jianqiang and Wang, Pengfei and Ding, Wei and Fu, Zheren and Xu, Yiheng and Ye, Jiabo and Zhang, Xi and Xie, Tianbao and Cheng, Zesen and Zhang, Hang and Yang, Zhibo and Xu, Haiyang and Lin, Junyang},
  journal={arXiv preprint arXiv:2502.13923},
  year={2025}
}

@article{liu2024multimodal,
  title={Multimodal recommender systems: A survey},
  author={Liu, Qidong and Hu, Jiaxi and Xiao, Yutian and Zhao, Xiangyu and Gao, Jingtong and Wang, Wanyu and Li, Qing and Tang, Jiliang},
  journal={ACM Computing Surveys},
  volume={57},
  number={2},
  pages={1--17},
  year={2024},
  publisher={ACM New York, NY}
}

@inproceedings{wei2019mmgcn,
  title={{MMGCN}: Multi-modal Graph Convolution Network for Personalized Recommendation of Micro-video},
  author={Wei, Yinwei and Wang, Xiang and Nie, Liqiang and He, Xiangnan and Hong, Richang and Chua, Tat-Seng},
  booktitle={Proceedings of the 27th ACM International Conference on Multimedia},
  pages={1437--1445},
  year={2019}
}

@article{tao2020mgat,
  title={{MGAT}: Multimodal Graph Attention Network for Recommendation},
  author={Tao, Zhulin and Wei, Yinwei and Wang, Xiang and He, Xiangnan and Huang, Xianglin and Chua, Tat-Seng},
  journal={Information Processing \& Management},
  volume={57},
  number={5},
  pages={102277},
  year={2020},
  publisher={Elsevier}
}

@inproceedings{zhang2021mining,
  title={Mining Latent Structures for Multimedia Recommendation},
  author={Zhang, Jinghao and Zhu, Yanqiao and Liu, Qiang and Wu, Shu and Wang, Shuhui and Wang, Liang},
  booktitle={Proceedings of the 29th ACM International Conference on Multimedia},
  pages={3872--3880},
  year={2021}
}

@inproceedings{zhai2025multimodal,
  title={Multimodal quantitative language for generative recommendation},
  author={Zhai, Jianyang and Mai, Zi-Feng and Wang, Chang-Dong and Yang, Feidiao and Zheng, Xiawu and Li, Hui and Tian, Yonghong},
  booktitle={International Conference on Learning Representations},
  volume={2025},
  pages={74424--74441},
  year={2025}
}

@article{fan2025towards,
  title={Towards Transfer-Efficient Multi-modal Sequential Recommendation with State Space Duality},
  author={Fan, Hao and Liu, Qingyang and Liu, Hongjiu and Hu, Yanrong and Fang, Kai},
  journal={arXiv preprint arXiv:2506.02916},
  year={2025}
}

@inproceedings{hidasi2016gru4rec,
  author    = {Hidasi, Bal{\'a}zs and Karatzoglou, Alexandros and Baltrunas, Linas and Tikk, Domonkos},
  title     = {Session-based Recommendations with Recurrent Neural Networks},
  booktitle = {International Conference on Learning Representations},
  year      = {2016}
}

@inproceedings{zhou2020s3rec,
  author    = {Zhou, Kun and Wang, Hui and Zhao, Wayne Xin and Zhu, Yutao and Wang, Sirui and Zhang, Fuzheng and Wang, Zhongyuan and Wen, Ji-Rong},
  title     = {{S$^3$-Rec}: Self-Supervised Learning for Sequential Recommendation with Mutual Information Maximization},
  booktitle = {Proceedings of the 29th ACM International Conference on Information and Knowledge Management},
  pages     = {1893--1902},
  year      = {2020}
}

@inproceedings{sun2019bert4rec,
  author    = {Sun, Fei and Liu, Jun and Wu, Jian and Pei, Changhua and Lin, Xiao and Ou, Wenwu and Jiang, Peng},
  title     = {{BERT4Rec}: Sequential Recommendation with Bidirectional Encoder Representations from Transformer},
  booktitle = {Proceedings of the 28th ACM International Conference on Information and Knowledge Management},
  pages     = {1441--1450},
  year      = {2019}
}

@inproceedings{hou2022unisrec,
  author    = {Hou, Yupeng and Mu, Shanlei and Zhao, Wayne Xin and Li, Yaliang and Ding, Bolin and Wen, Ji-Rong},
  title     = {Towards Universal Sequence Representation Learning for Recommender Systems},
  booktitle = {Proceedings of the 28th ACM SIGKDD Conference on Knowledge Discovery and Data Mining},
  pages     = {585--593},
  year      = {2022}
}

@inproceedings{qiu2021causalrec,
  author    = {Qiu, Ruihong and Wang, Sen and Chen, Zhi and Yin, Hongzhi and Huang, Zi},
  title     = {{CausalRec}: Causal Inference for Visual Debiasing in Visually-Aware Recommendation},
  booktitle = {Proceedings of the 29th ACM International Conference on Multimedia},
  pages     = {3844--3852},
  year      = {2021}
}

@inproceedings{yi2022mmgcl,
  author    = {Yi, Zixuan and Wang, Xi and Ounis, Iadh and Macdonald, Craig},
  title     = {Multi-modal Graph Contrastive Learning for Micro-video Recommendation},
  booktitle = {Proceedings of the 45th International ACM SIGIR Conference on Research and Development in Information Retrieval},
  pages     = {1807--1811},
  year      = {2022}
}

@inproceedings{wei2023mmssl,
  author    = {Wei, Wei and Huang, Chao and Xia, Lianghao and Zhang, Chuxu},
  title     = {Multi-Modal Self-Supervised Learning for Recommendation},
  booktitle = {Proceedings of the ACM Web Conference 2023},
  pages     = {790--800},
  year      = {2023}
}

@inproceedings{ziegler2005improving,
  author = {Ziegler, Cai-Nicolas and McNee, Sean M. and Konstan, Joseph A. and Lausen, Georg},
  title = {Improving Recommendation Lists Through Topic Diversification},
  booktitle = {Proceedings of the 14th International Conference on World Wide Web},
  pages = {22--32},
  year = {2005}
}
